\documentclass[pra, twocolumn,amsfonts,amsmath,amssymb,eufrak]{revtex4-1}

\usepackage{epsfig}
\usepackage{color}
\usepackage{bm}
\usepackage{hyperref}
\usepackage[dvipsnames]{xcolor}
\hypersetup{
    bookmarksnumbered=true, 
    unicode=false, 
    pdfstartview={FitH}, 
    pdftitle={}, 
    pdfauthor={}, 
    pdfsubject={}, 
    pdfcreator={}, 
    pdfproducer={}, 
    pdfkeywords={}, 
    pdfnewwindow=true, 
    colorlinks=true, 
    linkcolor=NavyBlue, 
    citecolor=NavyBlue, 
    filecolor=NavyBlue, 
    urlcolor=NavyBlue 
}

\usepackage{braket}

\usepackage{graphicx}
\usepackage{amsthm}

\usepackage{bookmark}

\newcommand{\eq}[1]{\begin{equation} #1 \end{equation}}
\newcommand{\eqa}[2]{\begin{equation} #1 \label{#2} \end{equation}}
\newcommand{\balign}[1]{\begin{align} #1 \end{align}}
\newcommand{\bcases}[1]{\begin{cases} #1 \end{cases}}

\newcommand{\mx}[1]{\begin{pmatrix}#1 \end{pmatrix}}

\newcommand{\bs}{\boldsymbol}

\newcommand{\figin}[4]
{\begin{figure}[tb]
\includegraphics[width= #1]{#2.pdf}
\caption{#3}
\label{f:#4}
\end{figure}}

\newcommand{\todayd}{\the\year/\the\month/\the\day}

\newcommand{\bib}{\bibitem}

\newcommand{\up}{\uparrow}
\newcommand{\down}{\downarrow}

\newcommand{\lmd}{\lambda}

\newcommand{\lb}{\label}
\newcommand{\nt}{\notag}
\newcommand{\Tr}{\mathrm{Tr}}

\newcommand{\bel}{\begin{easylist}}
\newcommand{\eel}{\end{easylist}}
\newcommand{\bi}[1]{\begin{itemize} #1 \end{itemize}}
\newcommand{\be}[1]{\begin{enumerate} #1 \end{enumerate}}

\newcommand{\eref}[1]{Eq.~\eqref{#1}}
\newcommand{\tref}[1]{Theorem.~\ref{t:#1}}

\newcommand{\lref}[1]{Lemma.~\ref{t:#1}}
\newcommand{\pref}[1]{Proposition.~\ref{t:#1}}
\newcommand{\fref}[1]{Fig.~\ref{f:#1}}
\newcommand{\sref}[1]{Sec.~\ref{s:#1}}

\def \({\left(}
\def \){\right)}
\def \[{\left[}
\def \]{\right]}
\newcommand{\la}{\left\langle}
\newcommand{\ra}{\right\rangle}
\newcommand{\abs}[1]{\left|#1\right|}

\newcommand{\sumtwo}[2]%
{\mathop{\sum_{#1}}_{#2}}
\newcommand{\sumthree}[3]%
{\mathop{\mathop{\sum_{#1}}_{#2}}_{#3}}
\newcommand{\sumfour}[4]%
{\mathop{\mathop{\mathop{\sum_{#1}}_{#2}}_{#3}}_{#4}} 
\newcommand{\prodtwo}[2]%
{\mathop{\prod_{#1}}_{#2}}
\newcommand{\mintwo}[2]%
{\mathop{\min_{#1}}_{#2}}
\newcommand{\maxtwo}[2]%
{\mathop{\max_{#1}}_{#2}}
\newcommand{\maxthree}[3]%
{\mathop{\mathop{\max_{#1}}_{#2}}_{#3}}
\newcommand{\limtwo}[2]%
{\mathop{\lim_{#1}}_{#2}}
\newcommand{\suptwo}[2]%
{\mathop{\sup_{#1}}_{#2}}
\newcommand{\supthree}[3]%
{\mathop{\mathop{\sup_{#1}}_{#2}}_{#3}}
\newcommand{\supfour}[4]%
{\mathop{\mathop{\mathop{\sup_{#1}}_{#2}}_{#3}}_{#4}} 
\newcommand{\inftwo}[2]%
{\mathop{\inf_{#1}}_{#2}}
\newcommand{\infthree}[3]%
{\mathop{\mathop{\inf_{#1}}_{#2}}_{#3}}
\newcommand{\inffour}[4]%
{\mathop{\mathop{\mathop{\inf_{#1}}_{#2}}_{#3}}_{#4}} 

\newcommand\calF{{\cal F}}

\newcommand{\bsa}{\boldsymbol{a}}
\newcommand{\bsb}{\boldsymbol{b}}

\newcommand{\bse}{\boldsymbol{e}}

\newcommand{\bsg}{\boldsymbol{g}}

\newcommand{\bsn}{\boldsymbol{n}}

\newcommand{\bsu}{\boldsymbol{u}}

\newcommand{\bsw}{\boldsymbol{w}}

\newcommand{\bsy}{\boldsymbol{y}}
\newcommand{\bsz}{\boldsymbol{z}}

\newcommand{\bsxi}{\boldsymbol{\xi}}

\newcommand{\bbE}{\mathbb{E}}

\newcommand{\ep}{\varepsilon}

\newcommand{\para}[1]{{\em #1}\/.---}

\newtheorem{thm}{Theorem}
\newtheorem{lm}[thm]{Lemma}
\newtheorem{pro}[thm]{Proposition}

\newcommand{\bthm}[1]{\begin{thm} #1 \end{thm}}
\newcommand{\blm}[1]{\begin{lm} #1 \end{lm}}
\newcommand{\bpro}[1]{\begin{pro} #1 \end{pro}}

\theoremstyle{definition}
\newtheorem{dfn}{Definition}

\newcommand{\omg}{\omega}
\newcommand{\diag}{{\rm diag}}
\newcommand{\ce}{c^{\rm e}}
\newcommand{\co}{c^{\rm o}}
\newcommand{\ced}{c^{\rm e \dagger}}
\newcommand{\cod}{c^{\rm o \dagger}}
\renewcommand{\ne}{n^{\rm e}}
\newcommand{\no}{n^{\rm o}}

\newcommand{\bpf}{\begin{proof}}
\newcommand{\epf}{\end{proof}}

\newcommand{\bbP}{\mathbb{P}}
\newcommand{\Deff}{D_{\rm eff}}

\def\rnum#1{\resizebox{0.5em}{\height}{\expandafter{\romannumeral #1}}}
\def\Rnum#1{\resizebox{0.5em}{\height}{\uppercase\expandafter{\romannumeral #1}}}

\begin{document}


\newcommand{\nameoftitle}{Provable subsystem thermalization from macroscopically nonuniform initial states}

\title{
\nameoftitle
}

\author{Naoto Shiraishi} 
\email{n-shiraishi@g.ecc.u-tokyo.ac.jp}
\affiliation{Graduate school of arts and sciences, The University of Tokyo, 3-8-1 Komaba, Meguro-ku, Tokyo 153-8902, Japan}%


\begin{abstract}
Thermalization phenomena in a one-dimensional quantum spin chain model with nearest-neighbor interaction are investigated.
We rigorously prove subsystem thermalization with subsystem size $o(L^{2/3})$ from any computational basis state.
Our result rigorously reproduces thermalization for any local observable from macroscopically nonequilibrium states including domain-wall initial configurations.
We also show that this subsystem size scaling is optimal, i.e., there exists an initial configuration which does not show subsystem thermalization with subsystem size of order $L^{2/3}$.
Interestingly, almost all energy eigenstates lose their thermal property in subsystem size with scaling $L^{1/2}$, implying that the subsystem thermalization without thermal energy eigenstates is observed in locally-interacting systems.
\end{abstract}

\maketitle

\twocolumngrid

\para{Introduction}
Understanding thermalization in isolated macroscopic quantum many-body systems is a central problem in research fields ranging from nonequilibrium statistical mechanics to strongly correlated electron systems~\cite{GE16}. 
Although the thermalization of generic macroscopic systems has been observed in numerous experiments~\cite{Tro12, Lan15} and numerical simulations~\cite{Rig08}, a general microscopic explanation based on quantum mechanics remains elusive. 
The eigenstate thermalization hypothesis (ETH), which claims that individual energy eigenstates are thermal, was once expected to provide a general explanation of thermalization~\cite{Rig08, KIH14, BMH14}. 
However, a systematic method to construct nonintegrable systems which thermalize despite violating the ETH has been established~\cite{SM17, MS17} and such exotic systems are now actively studied in the context of quantum many-body scars~\cite{Ber17, Tur18, SAP21, MBR22, Cha23}. 
Furthermore, determining whether a quantum many-body system thermalizes has been shown to be undecidable in a general setting~\cite{SM21}. 
These developments have motivated a shift from seeking a universal theory of thermalization to developing a deeper understanding of thermalization in specific settings and models.

One powerful approach is to introduce an ensemble of initial states and prove that a randomly sampled state thermalizes with high probability. 
With this problem setting, probabilistic thermalization has been proven for both specific models~\cite{HH22} and general settings~\cite{HH19, PC25, Yan26}.
However, the ensembles considered are often somewhat artificial and have often been restricted to spatially uniform ones. 
Such results do not capture the physically natural process of thermalization from macroscopically nonuniform initial states. 
Another approach is to prove relaxation back to equilibrium after a local perturbation of an equilibrium state. 
This return to equilibrium has been again established in both specific models~\cite{CMP14, PE25, RE25, SR26} and general settings~\cite{FBC17, DVR22}.
Here again, the initial state differs from equilibrium only locally, and thus this approach does not cover macroscopic nonuniformity. 
Moreover, the probabilistic nature of these results precludes conclusions about thermalization from a specified microscopic configuration obtained deterministically.
This difference is important since, as illustrated by typicality arguments~\cite{PSW06, Rei07}, random sampling can easily give rise to thermal properties. 
Even if the sampled initial states themselves are far from equilibrium, statistical features conducive to thermalization may already be built into these states through the probabilistic sampling procedure.

More refined results have been obtained for free-particle systems and systems that can be mapped onto them. 
In particular, thermalization from macroscopically nonuniform initial states has been rigorously established for particle-density observables~\cite{ST24, Tas25}, and even the associated physical relaxation time scale has been derived~\cite{HK26}. 
These results, however, do not establish thermalization for density-density correlations and other arbitrary observables on a subsystem. 
Other studies have revealed subsystem thermalization of free fermion systems~\cite{Glu16, Glu19}, though macroscopically nonuniform initial states are out of the scope of their results.
Some other approaches based on solvable models have established subsystem thermalization in systems with weak nonlocal interactions~\cite{Roo25, Tas26} or all-to-all couplings~\cite{HH22}, at the expense of spatial locality. 
A rigorous demonstration of physical thermalization, subsystem thermalization from specified nonuniform initial states in a system with strictly local interactions, remains an important missing piece in our understanding of thermalization.

In this Letter, we rigorously establish subsystem thermalization, without relying on any unproved hypotheses, for a one-dimensional quantum spin system with only nearest-neighbor interactions, including macroscopically nonuniform initial states. 
Specifically, in a perturbed XX chain of length $L$, every computational-basis initial state thermalizes on subsystems of size $o(L^{2/3})$. 
This scaling is tight: some initial states fail to thermalize on subsystems of size $\ell \sim c L^{2/3})$ with any $c$. 
Moreover, we also show that almost all computational-basis initial states thermalize on subsystems of any sublinear size $o(L)$. 
Remarkably, the weak ETH in this model holds only for subsystems of size $o(L^{1/2})$. 
Thus, at intermediate subsystem sizes, thermalization occurs even though almost all energy eigenstates are nonthermal.

\para{Setting}
Consider a one-dimensional spin-$1/2$ chain of odd prime length $L$ with periodic boundary conditions. 
We label the sites by $\{0,1,\ldots , L-1\}$, identifying site $L$ with site $0$. 
Our Hamiltonian is a perturbed XX chain with a phase twist,
\eqa{
H=H^{0,L}+\ep_L V^L
}{def-H-m}
with
\balign{
H^{0,L}&:=\sum_{j=0}^{L-1}\left[t_L(e^{i\theta_L}S^+_jS^-_{j+1}+e^{-i\theta_L}S^-_jS^+_{j+1})+\sigma^z_j\right], \\
V^L&:=\sigma_1^z+\sum_{j=1}^{L-1}\left[\frac{h_j}{\sqrt{2}}(\sigma^x_{j+1}+\sigma^z_{j+1})+g_j \sigma^z_j\sigma^z_{j+1}\right], \lb{def-VL-m}
}
where $t_L$, $\theta_L$, $h_j$, and $g_j$ are parameters to be specified suitably. 
Importantly, the interactions are strictly nearest-neighbor, with no longer-range couplings. 
The phase twist $\theta_L$ and the perturbation $\ep_L V^L$ are introduced to lift the energy degeneracies of $H^{0,L}$ and the degeneracies of the nonzero energy gaps of $H$, respectively. 
We have large arbitrariness in three parameters $\theta_L$, $h_j$, and $g_j$; in fact all but finitely many choices of parameters allow us to derive the desired results.
The perturbation strength $\ep_L$ is chosen sufficiently small so that the results for the eigenstates and diagonal ensembles of $H^{0,L}$ carry over to $H$. 
We briefly discuss thermalization in the absence of the perturbation ($\ep_L=0$) at the end of this Letter.

Let $\rho(t)$ denote the time-evolved state from an initial state $\rho(0)$ under the Hamiltonian in \eref{def-H-m}. 
We consider an accessible subsystem $A$ on the consecutive sites $\{0,1,\ldots , \ell-1\}$. 
Subsystem thermalization on $A$ means that the reduced density matrices of $\rho(t)$ and a Gibbs state $\tau$ corresponding to the initial state become indistinguishable for most times, or, equivalently,
\eqa{
\lim_{L\to \infty}\overline{\|\rho_A(t)-\tau_A\|_1}=0,
}{def-sub-thermalization}
where $\overline{f(t)}:=\lim_{T\to \infty}\frac1T\int_0^T f(t)dt$ denotes the long-time average of $f(t)$.

\para{Main result}
We consider computational-basis initial states, i.e., product states in which each spin is either $\ket{\up}$ or $\ket{\down}$. 
Let $\nu$ be the ratio of up spins in this state.
Our first result shows that every such state with $0<\nu<1$ thermalizes on subsystems of size $\abs{A}=o(L^{2/3})$ (see also \fref{claim}).

\bthm{[Arbitrary initial state]\lb{t:main-arbitrary-m}
Let $\abs{A}=o(L^{2/3})$. 
For an arbitrary computational-basis state $\ket{X}$ with $0<\nu<1$, set $\rho(0)=\ket{X}\bra{X}$. 
Then, the time-evolved state $\rho(t)$ under the Hamiltonian $H$ in \eref{def-H-m} thermalizes to the corresponding Gibbs state $\tau$ in the sense of \eref{def-sub-thermalization}.
}

Since this theorem imposes no restrictions on the computational-basis configuration, it encompasses subsystem thermalization from macroscopically nonuniform initial states, such as a state with all spins down in the left half and all spins up in the right half. 
We note that the scaling $\abs{A}=o(L^{2/3})$ is tight: 
The N\'eel initial state $\ket{\up \down \up\down \cdots}$ fails to thermalize on subsystems of size $\abs{A}=c \lceil L^{2/3}\rceil$ with any $c>0$.

For computational-basis states drawn from a Bernoulli product distribution, the subsystem size can be extended to $o(L)$. 
Let $\bbP_{X,\rho}$ denote the probability measure over initial configurations $X$ obtained by independently assigning each spin to be up with probability $\rho$.

\bthm{[Typical initial state]\lb{t:main-typical-m}
Let $\abs{A}=o(L)$, and set $\rho(0)=\ket{X}\bra{X}$, where the computational-basis state $\ket{X}$ is sampled from a Bernoulli product distribution with fixed spin-up probability $0<\rho<1$. 
Then, with probability tending to unity, the time-evolved state $\rho(t)$ under the Hamiltonian $H$ in \eref{def-H-m} thermalizes to the corresponding Gibbs state $\tau$ in the sense of \eref{def-sub-thermalization}. 
Namely, for any $\delta>0$,
\eq{
\lim_{L\to \infty}\bbP_{X,\rho}[\overline{\|\rho_A(t)-\tau_A\|_1}>\delta]=0
}
is satisfied.
}

\figin{8.5cm}{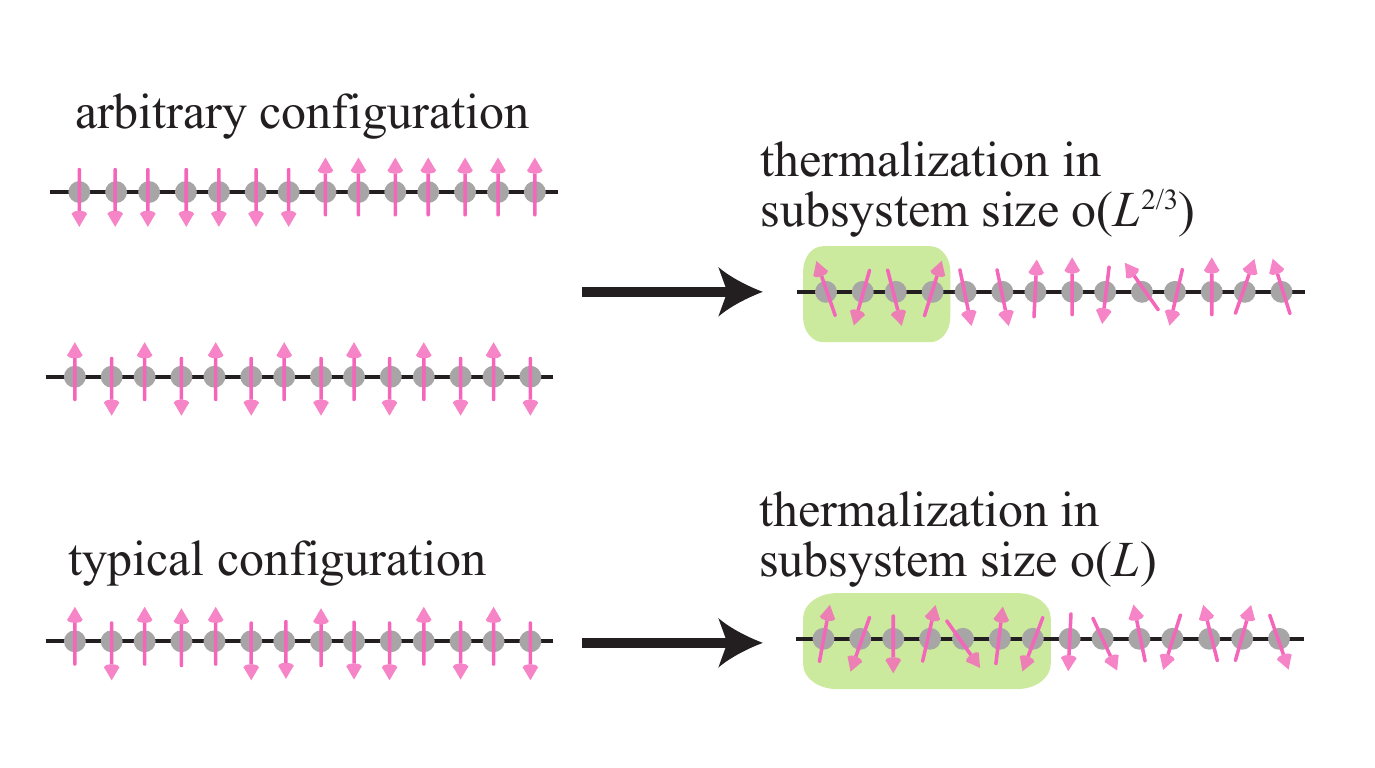}{
Schematic of the claims of \tref{main-arbitrary-m} and \tref{main-typical-m}.
We can prove subsystem thermalization with subsystem size $\abs{A}=o(L^{2/3})$ from an arbitrary computational basis state (\tref{main-arbitrary-m}) and with subsystem size $\abs{A}=o(L)$ from a typical computational basis state drawn from a Bernoulli product distribution (\tref{main-typical-m}).
}{claim}

Although this theorem is probabilistic, one can also construct explicit initial states that thermalize on subsystems of any sublinear size $o(L)$. 
In particular, for an odd prime $L$, we have such a configuration in which the spin at site $i$ is up if and only if $i$ is a quadratic residue modulo $L$. 
Thermalization on subsystems of size $o(L)$ can be established for this number-theoretic configuration.

To our knowledge, previous rigorous demonstrations of thermalization without unproved hypotheses have been restricted either to subsystem thermalization from macroscopically uniform states, including ensemble-based approaches and relaxation from locally perturbed equilibrium states, or to thermalization for particle-density observables alone. 
Stronger results have often relied on all-to-all interactions. 
In contrast, \tref{main-arbitrary-m} provides the first rigorous demonstration of subsystem thermalization from macroscopically nonuniform, deterministic configurations. 
Furthermore, the one-dimensional model with only nearest-neighbor interactions realizes thermalization in a spatially local quantum many-body system. 

Note that our thermalization results crucially rely on the choice of computational-basis states as initial states. 
Indeed, free-fermion systems are known not to thermalize from general nonequilibrium initial states~\cite{SR26, CE13, LMV15, Cau16}. 
By focusing on a physically natural yet restricted class of initial states, namely computational-basis states, we are able to establish rigorous and strong results on thermalization.

\para{Weak ETH}
Remarkably, the thermalization established here cannot be attributed to the weak ETH, stating that almost all energy eigenstates are thermal. 
The weak ETH is usually formulated for subsystems of fixed size $\abs{A}=O(1)$ and, in this sense, has been proved for a broad class of systems~\cite{Mor16}, including the present model. 
Here we ask how large the subsystem can be while the weak ETH remains valid.
Namely, how large the reduced density matrices of an energy eigenstate $\ket{E_i}$ and the Gibbs state $\tau$ are indistinguishable? 
We find that the weak ETH holds for $\abs{A}=o(L^{1/2})$. 
Conversely, if $\lim_{L\to \infty}\abs{A}^2/L>0$, almost all energy eigenstates are nonthermal on $A$.

\blm{[Validity and failure of the weak ETH]\lb{t:weakETH-m}
Let $\bbP_{E_i}$ denote the uniform probability measure over the energy eigenstates in an energy shell of the Hamiltonian $H$ in \eref{def-H-m}. 
If $\abs{A}=o(L^{1/2})$, then, for any $\delta>0$,
\eq{
\lim_{L\to\infty}\bbP_{E_i}[\|\ket{E_i}\bra{E_i}_A-\tau_A\|_1>\delta]=0.
}
Conversely, for $0<\nu<1$, if $\lim_{L\to \infty}\frac{\abs{A}^2}{L}>0$ holds, then there exists a $\delta'>0$ such that
\eq{
\lim_{L\to\infty}\bbP_{E_i}[\|\ket{E_i}\bra{E_i}_A-\tau_A\|_1>\delta']=1.
}
}

This result implies that, at subsystem sizes intermediate between $L^{1/2}$ and $L^{2/3}$, all computational-basis initial states with $0<\nu<1$ thermalize even though almost all energy eigenstates are nonthermal. 
In the case of the N\'eel state in this regime, cancellations among different eigenstate contributions enable thermalization on subsystems larger than those on which individual eigenstates are thermal. 
The origins of the three distinct subsystem-size scalings are discussed later.
Thermalization without weak ETH has been reported for all-to-all coupling particle systems~\cite{HH22}, and our result establishes that this phenomenon is not an artifact in mean-field models but a physical one in finite-dimensional systems.

\para{Proof outline}
Our proof of thermalization proceeds in two steps: (1) establishing convergence of the long-time average (the diagonal ensemble) to the Gibbs state on the subsystem, and (2) establishing the suppression of temporal fluctuations around the long-time average.
We here draw the outline of the proofs, and present their full proofs in the Supplemental Material~\cite{SM}.

We first outline step (1). 
Since the infinitesimal perturbation $\ep_L V^L$ is introduced only for lifting energy-gap degeneracies and thereby ensure equilibration to the diagonal ensemble, we work with the unperturbed Hamiltonian $H^{0,L}$ in this step. 
It is convenient to apply the Jordan-Wigner transformation and work with the free-fermion Hamiltonian
\balign{
H'^{0,L}=&\sum_{j=0}^{L-1}\left[t(e^{i\theta_L}c^\dagger_jc_{j+1}+e^{-i\theta_L}c^\dagger_{j+1}c_j)+n_j\right] \nt \\
&+(2n-L)I, \lb{def-H'-m}
}
with identification $c_L=(-1)^{n-1}c_0$.
Its $n$-particle eigenstates are specified by sets $K$ of $n$ wave numbers, which we denote by $\ket{K}$. 
We define the correlation matrix
\eq{
C^K_{ij}:=\braket{K|c_j^\dagger c_i|K}.
}
In the reference Gibbs state, every single-particle mode is independently occupied with probability $\nu:=n/L$. 
To discuss the convergence, we introduce the deviation of the correlation matrix of an individual energy eigenstate from that of the Gibbs state on $A$ written as
\eq{
T_K:=C_A^K-\nu I_\ell,
}
where $C_A^K$ is the restriction of $C^K$ to $A$. 
Then, the trace-norm distance between the reduced diagonal ensemble and the reduced Gibbs state can be bounded by using a weighted sum over orders $r$ of the quantities
\eqa{
\sum_{\substack{I,J\subset A \\ \abs{I}=\abs{J}=r}} \abs{\bbE_K\det (T_K)_{I,J}}^2,
}{r-bound}
where $(T_K)_{I,J}$ denotes the submatrix with rows $I$ and columns $J$, and $\bbE_K$ denotes the expectation over eigenstates $\ket{K}$ sampled with weights given by their squared overlaps with the initial Fock state. 
Exploiting Gaussianity~\cite{Bra05} and other properties of the diagonal ensemble, we control the full sum, whose relevant scaling is already visible in the $r=2$ contribution. 
The resulting bounds establish convergence of the reduced diagonal ensemble to the reduced Gibbs state at the respective subsystem sizes.

We next outline step (2). 
It has been shown in Ref.~\cite{ST24} that $H^{0,L}$ is nondegenerate for sufficiently small nonzero $\theta_L$. 
Furthermore, if $V^L$ has no resonances (no degenerate nonzero energy gaps), then $H$ also has no resonance for almost every $\ep_L$~\cite{KLW15, HH19}. 
The effective dimension of a Fock initial state can readily be shown to be sufficiently large to satisfy the equilibration criterion of Ref.~\cite{Lin09}. 
Therefore our remaining task is to construct explicitly a resonance-free $V^L$ with only nearest-neighbor interactions. 
To this end, we recursively construct $V^{L+1}$ from a $V^L$ satisfying the following two conditions:
\bi{
\item $V^L$ has no resonances.
\item All eigenstates of $V^L$ have distinct expectation values of $\sigma_L^z$.
}
Although what we need is only the first condition, the second condition is crucial for lifting the resonances of $V^{L+1}$.

\para{Origin of the three scaling exponents}
We now explain the three distinct subsystem-size scalings: $o(L^{1/2})$ for individual typical eigenstates, $o(L^{2/3})$ for arbitrary computational-basis initial states, and $o(L)$ for typical computational-basis initial states. 
The subsystem distances between the corresponding diagonal ensembles (or individual eigenstates) and the Gibbs state are controlled by the minor expansion in \eref{r-bound}. 
To gain insight into these scalings, we focus on low orders in $r$.

A direct computation shows that the diagonal entries of $T_K$ vanish, and its off-diagonal entries depend only on the separation $i-j$:
\eqa{
(T_K)_{i,j}=t_{i-j}=\frac1L \sum_{k=0}^{L-1} (\xi_k-\nu)e^{2\pi i k (i-j)/L},
}{def-t}
where $\xi_k$ is the indicator of $k\in K$. 
A typical nonzero Fourier component $t_d$ is of order $L^{-1/2}$.

\figin{8cm}{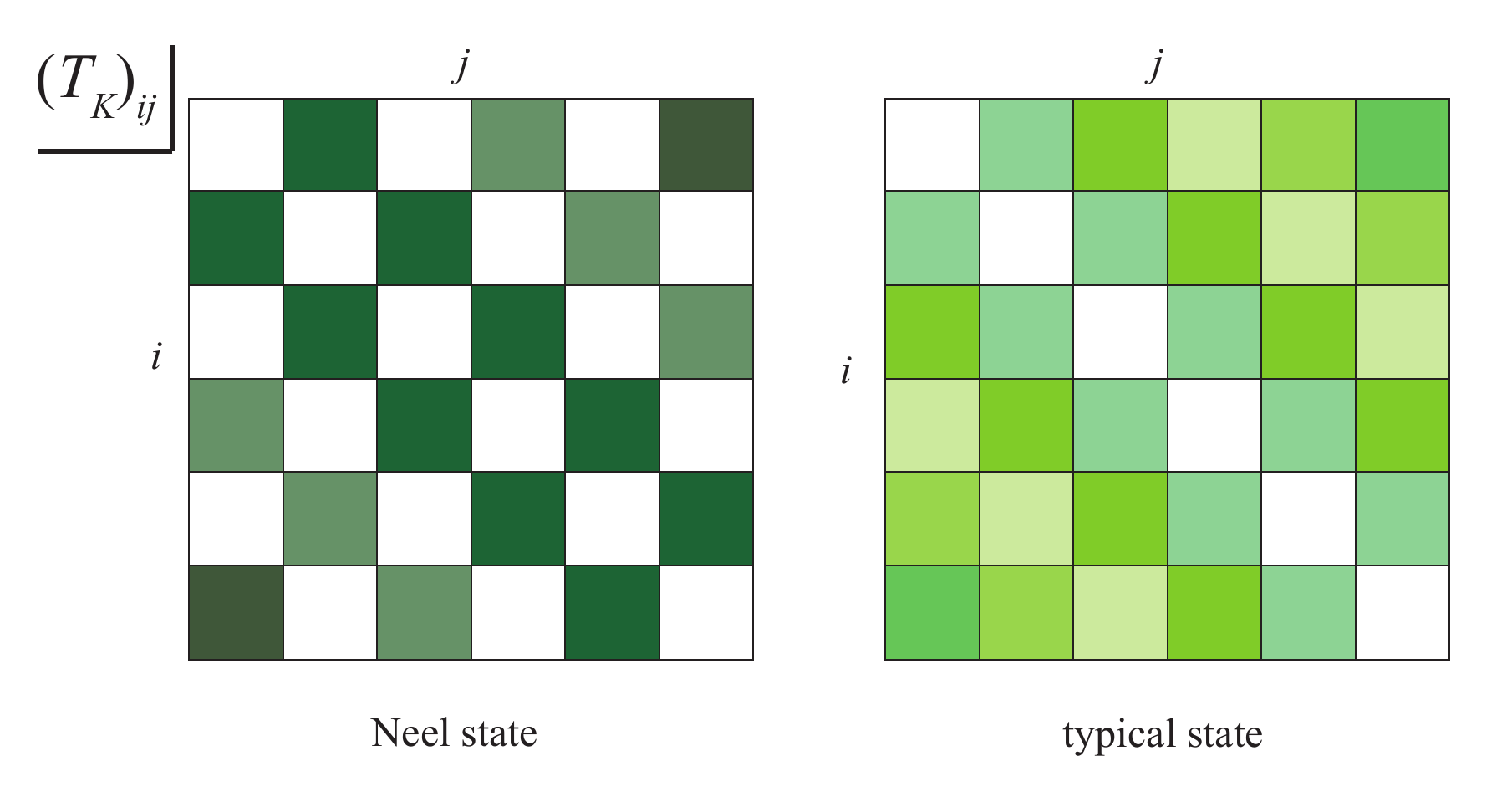}{
Schematics of the matrix elements of the centered correlation matrix $T_K$ for the N\'eel state and a typical computational basis state.
The color represents the magnitude of the absolute value of the matrix element $\bbE_K \abs{(T_K)_{ij}}^2$.
In the case of the N\'eel state with even $L$, a matrix element $(T_K)_{ij}$ vanishes if $i-j$ is even, which prevents subsystem thermalization with subsystem size $\abs{A}=O(L^{2/3})$.
On the other hand, a typical computational basis state has $(T_K)_{ij}$'s with close absolute values for all $i$ and $j$.
}{correlation}

We first consider \eref{r-bound} at $r=1$. 
For an individual eigenstate, there is no average $\bbE_K$, and \eref{r-bound} reduces to $\sum_{i,j\in A}\abs{t_{i-j}}^2$. 
Since there are of order $\ell^2$ terms, this sum scales as $\ell^2/L$. 
Its vanishing leads to the scaling $\ell=o(L^{1/2})$ for the validity of the weak ETH.

For the diagonal ensemble of a Fock initial state, by contrast, $\bbE_K t_{i-j}=0$, so the $r=1$ contribution vanishes identically. 
We therefore examine the $r=2$ contribution. 
Writing $I=\{i,j\}$ and $J=\{k,l\}$, we have $\bbE_K\det (T_K)_{I,J}=\bbE_K[t_{i-k}t_{j-l}]-\bbE_K[t_{i-l}t_{j-k}]$. 
Since Fourier components with different absolute wave numbers are uncorrelated ($\bbE_K[t_dt_{d'}]=0$ for $\abs{d}\neq\abs{d'}$), this expression can be nonzero only if $i+j=k+l$ (mod $L$).

For typical Fock initial states, the second moments of the nonzero Fourier components behave as $\bbE_K\abs{t_d}^2=\nu(1-\nu)/L+O(L^{-3/2})$ for fixed nonzero $d$. 
Thus, for terms with four distinct sites, the leading contributions cancel, leaving $\bbE_K[t_{i-k}t_{j-l}]-\bbE_K[t_{i-l}t_{j-k}]$ typically of order $L^{-3/2}$. 
Since only terms satisfying $i+j=k+l$ contribute, there are of order $\ell^3$ such terms, giving a contribution of order $\ell^3/L^3$. 
The terms with $I=J$ give at most an additional $O(\ell^2/L^2)$ contribution. 
These estimates yield the scaling $\ell=o(L)$ for subsystem thermalization for typical Fock initial states.

For the N\'eel initial state with even $L$, in contrast, $\bbE_K\abs{t_d}^2$ is zero for even $d$ and equals $1/(2L)$ for odd $d$ (see \fref{correlation}).
The N\'eel state with odd $L$ shows a similar behavior but with some modification.
Thus, when both $i-j$ and $k-l$ are odd and $i+j=k+l$, the leading contributions to $\bbE_K[t_{i-k}t_{j-l}]-\bbE_K[t_{i-l}t_{j-k}]$ do not cancel, leaving terms of order $L^{-1}$. 
There are again of order $\ell^3$ such terms, and \eref{r-bound} is consequently of order $\ell^3/L^2$. 
This explains the scaling $\ell=o(L^{2/3})$ for subsystem thermalization for arbitrary Fock initial states.

\para{The case without perturbation}
In the preceding theorems, equilibration, i.e., the suppression of temporal fluctuations around the long-time average, has been established for the Hamiltonian $H$ with the infinitesimal perturbation $\ep_L V^L$. 
Since this perturbation contains $\sigma^x$ terms, the Jordan-Wigner transformation generates nonlocal interaction terms, and the resulting model can no longer be interpreted as a fermion system with only nearest-neighbor interactions. 
On the other hand, previous studies have demonstrated thermalization in unperturbed free-fermion systems~\cite{ST24, Tas25}. 
We therefore briefly examine equilibration under the unperturbed Hamiltonian $H^{0,L}$.

Although the unperturbed Hamiltonian $H^{0,L}$ is nondegenerate, it generally has resonances. 
Nevertheless, a more direct analysis of the reduced state establishes equilibration to the diagonal ensemble, and hence thermalization in the present setting is shown for $\ell=o(\sqrt{L})$. 
Conversely, one can show that temporal fluctuations do not vanish when $\ell$ scales as $\sqrt{L}$ or faster. 
The reason is analogous to that underlying the validity threshold of the weak ETH: 
The time-evolved state remains Gaussian, and the typical trace-norm fluctuations exhibit the same scaling as for individual energy eigenstates.

\para{Discussion}
We have rigorously established subsystem thermalization from arbitrary computational-basis initial states in a one-dimensional quantum spin system with only nearest-neighbor interactions. 
In particular, our results prove thermalization from macroscopically nonuniform initial states, providing a setting in which the approach to equilibrium from macroscopic nonequilibrium can be studied rigorously and shedding light on thermalization in quantum many-body systems.

We have further identified the precise subsystem-size thresholds for thermalization. 
In doing so, we have revealed a regime in which thermalization occurs even though almost all energy eigenstates are nonthermal. 
This finding suggests that the properties of individual energy eigenstates are insufficient to understand thermalization and that how these eigenstates are combined also plays a crucial role. 
Recently the size of the accessible subsystem has been identified as a key factor in microscopic derivations of the second law of thermodynamics~\cite{Chi26, HU26}. 
While previous studies have often focused on subsystems of fixed size $O(1)$, our results precisely delineate the scales on which thermal behavior emerges. 
In light of the aforementioned studies of the second law, our findings point to the importance of explicitly accounting for subsystem size in a microscopic theory of thermodynamics.

Although the perturbation renders our model nonintegrable, its strength is so small that the analysis essentially reduces to that of a free system (the XX chain). 
In fact, many of our analytical results crucially rely on this free-particle structure. 
Of course, this structure is rather special, and most physically natural quantum many-body systems cannot be mapped onto free particles. 
Establishing thermalization from macroscopically nonuniform initial states in genuinely interacting systems remains an important challenge for future work.

{\it Acknowledgments.} ---
NS thanks Sa\'{u}l Pilatowsky Cameo for helpful comments.
NS was supported by JSPS KAKENHI Grant Numbers JP26K00021, JP26K17048, and JST ERATO Grant No. JPMJER2302, Japan.


{\it AI declaration.} ---
NS used openAI's chatGPT (GPT-5.6 Sol Pro, GPT-6 Pro, and GPT-6.2 Sol) for establishing the proofs of main theorems and polishing the presentation.
NS verified all the proofs.

\let\oldaddcontentsline\addcontentsline
\renewcommand{\addcontentsline}[3]{}


\let\addcontentsline\oldaddcontentsline

\clearpage

\pagestyle{plain}

\setcounter{page}{1}
\setcounter{figure}{0}
\renewcommand{\thefigure}{S.\arabic{figure}}

\makeatletter
\long\def\@makecaption#1#2{{
\advance\leftskip1cm
\advance\rightskip1cm
\vskip\abovecaptionskip
\sbox\@tempboxa{#1: #2}%
\ifdim \wd\@tempboxa >\hsize
 #1: #2\par
\else
\global \@minipagefalse
\hb@xt@\hsize{\hfil\box\@tempboxa\hfil}%
\fi
\vskip\belowcaptionskip}}
\makeatother
\newcommand{\vo}{\upsilon}
\newcommand{\midskip}{\vspace{3pt}}

\setcounter{thm}{0}
\renewcommand{\thethm}{S.\arabic{thm}}
\renewcommand{\thedfn}{S.\arabic{dfn}}
\renewcommand{\thelm}{S.\arabic{lm}}
\renewcommand{\thepro}{S.\arabic{pro}}


\renewcommand{\bibnumfmt}[1]{[S#1]}
\renewcommand{\citenumfont}[1]{S#1}

\onecolumngrid


\begin{center}
{\large \bf Supplemental Material for  \protect \\ 
  ``\nameoftitle'' }\\
\vspace*{0.3cm}
Naoto Shiraishi$^{1}$
\vspace*{0.1cm} \\
{$^{1}${\it Graduate school of arts and sciences, The University of Tokyo} }
\end{center}

\setcounter{equation}{0}
\renewcommand{\theequation}{S.\arabic{equation}}

In this Supplemental Material, we provide the complete proof of the results shown in the main text, especially \tref{main-arbitrary-m}, \tref{main-typical-m}, and \lref{weakETH-m}.

\tableofcontents

\section{Overview}

\subsection{Setting and basic strategy}

Our $S=1/2$ spin chain Hamiltonian with length $L$ is
\eqa{
H=H^{0,L}+\ep_L V^L
}{def-H}
with
\balign{
H^{0,L}&:=\sum_{j=0}^{L-1}\[ t(e^{i\theta_L}S^+_jS^-_{j+1}+e^{-i\theta_L}S^-_jS^+_{j+1})+\sigma^z_j\] , \\
V^L&:=\sigma_1^z+\sum_{j=1}^{L-1}\[ \frac{h_j}{\sqrt{2}}(\sigma^x_{j+1}+\sigma^z_{j+1})+g_j \sigma^z_j\sigma^z_{j+1}\] , \lb{def-VL}
}
where $\sigma^x_j,\sigma^y_j,\sigma^z_j$ are the Pauli operators on site $j$, and $S^\pm:=(\sigma^x\pm i\sigma^y)/2$ is a lift operator.
We will choose parameters $t$, $\theta_L$, $h_j$, and $g_j$ suitably.
The small parameter $\ep_L$ represents the strength of the perturbation term which quickly goes to zero as $L\to \infty$.

Since we set nondegenerate $H^{0.L}$, for each fixed $L$, energy eigenstates, diagonal ensembles, and effective dimensions change continuously with respect to a perturbation on the Hamiltonian.
This fact confirms that we can safely replace the perturbed Hamiltonian $H$ with a sufficiently small $\ep_L$ by the unperturbed Hamiltonian $H^{0,L}$ in our argument as long as our subject is the aforementioned quantities.
To achieve this trick, we set parameters for each $L$ separately.

Thus, in the most of the proof, we employ the unperturbed Hamiltonian $H^{0,L}$ instead of the perturbed Hamiltonian $H$ itself.
More precisely, we treat its Jordan-Wigner transformation, which is the free fermion Hamiltonian
\eqa{
H'^{0,L}=\sum_{j=0}^{L-1}\[ t(e^{i\theta_L}c^\dagger_jc_{j+1}+e^{-i\theta_L}c^\dagger_{j+1}c_j)+2n_j-1\] 
}{def-H'}
with identification $c_L=(-1)^{n-1}c_0$.
Note that $V^L$ does not conserve the particle number, and thus the above transformation is justified only for unperturbed Hamiltonian $H^{0,L}$.

We also set the hopping term $t$ sufficiently small.
This choice has two roles.
First, this guarantees the non-degeneracy among sectors with different particle numbers.
Second, and more importantly, the infinite temperature Gibbs states of the fermion system with a fixed particle number (i.e., equipartition distribution) and the original spin systems with a suitable temperature coincide asymptotically (see \sref{G-B-equivalence}).
Due to this equivalence, we can identify the Gibbs state corresponding to the initial Fock state $\ket{X}$ with particle density $\nu$ to the Bernoulli product states with parameter $\nu$, which is a Gibbs state of the original spin system with a suitable temperature.
Note that this state does not have fixed particle number, though the infinite temperature Gibbs of the fermion system with a fixed particle number is locally indistinguishable from this Bernoulli product state with a vanishing error.

\subsection{Proof outline}

The proofs of \tref{main-arbitrary-m} (thermalization from arbitrary computational basis state) and \tref{main-typical-m} (thermalization from typical computational basis state) consist of two steps.
In the first step, we treat the unperturbed Hamiltonian $H^{0,L}$ and show the convergence of the long-time average (the diagonal ensemble $\omega_X$) to the Gibbs state $\tau_\nu$ in subsystem $A$ in the thermodynamic limit, which is discussed in \sref{d-t}.
For $\abs{A}=o(L^{2/3})$, \tref{d-t-arbitrary} shows
\eq{
\lim_{L\to \infty}\|\omg_{X,A}-\tau_{\nu,A}\|_1=0
}
with arbitrary computational basis state $\ket{X}$.
We show in \tref{2/3-tight} that the scaling $L^{2/3}$ is tight.
For $\abs{A}=o(L)$, \tref{d-t-typical} shows the same convergence with typical computational basis states $\ket{X}$ sampled from a Bernoulli product distribution, i.e., 
\eq{
\lim_{L\to \infty}\bbP_X [\|\omg_{X,A}-\tau_{\nu,A}\|_1 >\delta]=0
}
for any $\delta>0$.
In this step, we actually treat the unperturbed fermion system with Hamiltonian $H'^{0,L}$.

In the second step, we show that temporal fluctuation of the time-evolved state around the long-time average vanishes in the thermodynamic limit, which is discussed in \sref{relax}.
We first show that the spin Hamiltonian $H$ has no degeneracy and no resonance.
This is shown by (i) proving no degeneracy of $H^{0,L}$, (ii) constructing $V^L$ with no resonance, and (iii) proving no resonance of $H$ for almost all $\ep_L$.
Since (i) is shown in Ref.~\cite{ST24-s}, and (iii) can be shown by techniques presented in Refs.~\cite{KLW15-s, HH19-s}, the most difficult part is (ii), where we treat a spin system, not a fermion system.
We then apply the relaxation bound for systems with no degeneracy and no resonance:
\eq{
\overline{\|\rho_A(t)-\omega_{X,A}\|_1}\leq \frac{d_A}{\sqrt{\Deff}},
}
where $d_A$ is the Hilbert space dimension of $A$, and $\Deff$ is the effective dimension of the initial state.
We finally show that 
\eq{
\lim_{L\to \infty}\frac{d_A}{\sqrt{\Deff}}=0.
}
In the last assertion, we again work with the unperturbed fermion system.

A reader who does not interested in the optimal subsystem size can find an alternative short proof of subsystem thermalization with $\abs{A}=o(L^{1/2})$ in \sref{short}.
Importantly, this proof does not rely on the perturbation term $V^L$, and thus this proof serves as the proof of subsystem thermalization in unperturbed spin systems and free fermion systems.

\medskip

The proof of \lref{weakETH-m} (validity and failure of weak ETH) is similar to the first step of the above proof outline, which is discussed in \sref{weakETH}.
We work with the unperturbed fermion system.
Let $\bbP_K$ be the probability in uniform sampling of energy eigenstates.
We show that for any $\delta>0$
\eq{
\lim_{L\to \infty}\bbP_K[\|\ket{K}\bra{K}_A-\tau_{\nu,A}\|_1>\delta]=0
}
holds for $\abs{A}=o(\sqrt{L})$, and there exists $\delta'>0$ satisfying
\eq{
\lim_{L\to \infty}\bbP_K[\|\ket{K}\bra{K}_A-\tau_{\nu,A}\|_1>\delta']=1
}
for $0<\nu<1$ and $\lim_{L\to \infty}\frac{\abs{A}}{\sqrt{L}}>0$.

\section{Basic tools}

\subsection{Fourier space and Slater state}

We consider an $n$ free fermion system with length $L$.
Its Hamiltonian is given by \eref{def-H'} with a suitable choice of $\theta_L$ for the absence of degeneracy.
Let $X$ be a configuration in the Fock space.
Denoting a Slater state with a momentum set $K$ ($\abs{K}=n$) by $\ket{K}$, we have an expression of the diagonal ensemble of this initial state $\ket{X}$ as
\eq{
\omg_X:=\sum_K w_X(K)\ket{K}\bra{K},
}
where the summation runs over all possible momentum sets $K$ with size $n$.
The weight $w_X(K)$ is given by $w_X(K)=\abs{\braket{X|K}}^2$.
Below, we given an alternative useful expression of $w_X(K)$.

Consider the Fourier matrix $F$ whose matrix element is given by
\eq{
F_{xk}=\frac{1}{\sqrt{L}}e^{2\pi i xk/L}.
}
The Fourier matrix can be understood as a set of eigenvectors of the single-particle free fermion:
\eq{
F=\mx{\bse_0&\bse_1&\cdots &\bse_{L-1}}
}
with
\eqa{
\bse_k:=\mx{\frac{1}{\sqrt{L}} \\ \frac{1}{\sqrt{L}}e^{2\pi i k/L} \\ \frac{1}{\sqrt{L}}e^{4\pi i k/L} \\ \vdots \\ \frac{1}{\sqrt{L}}e^{2(L-1)\pi i k/L}}.
}{def-bse}
Using this, the coefficients $w_X(K)$ can be written as
\eq{
w_X(K)=\abs{\det F_{X,K}}^2,
}
where the $n\times n$ matrix $F_{X,K}$ is a submatrix of rows $X$ and columns $K$.
The above expression can be understood as follows:
We expand the state of $n$ particles on $X=\{x_1,x_2\ldots ,x_n\}$ by a set of momentums $K=\{ k_1,k_2,\ldots , k_n\}$.
There are $n!$ possible assignments between $n$ positions and $n$ momentums.
In each assignment $x_i\to u_{k_{\pi(i)}}$, the coefficient is $\prod_i F_{x_i, k_{\pi(i)}}$ up to signs.
These products is exactly the same as what we see in $\det F_{X,K}$.

\subsection{Gaussian state}

We here briefly review Gaussian states in fermion systems.
Detailed explanations on Gaussian states can be found in Ref.~\cite{Bra05-s}.
 
We introduce a {\it number-conserving fermionic Gaussian state}, which is a state expressed as
\eq{
\rho=\frac{e^{-\sum_{i,j}Q_{ij}c^\dagger_ic_j}}{\Tr_{\calF}[e^{-\sum_{i,j}Q_{ij}c^\dagger_ic_j}]}=\frac{e^{-\sum_{i,j}Q_{ij}c^\dagger_ic_j}}{\det[I+e^{-Q}]}
}
with a Hermitian matrix $Q$.
Here, $\Tr_{\calF}$ is a trace in terms of the fermion space.
We include their limits also as number-conserving fermionic Gaussian state.
In the following, we simply write a Gaussian state to refer a number-conserving fermionic Gaussian state in case of no confusion.

One big advantage of Gaussian states lies in the fact that a Gaussian state $\rho$ is fully characterized by the correlation matrix $C$:
\eq{
C_{ij}=\Tr[\rho c^\dagger_j c_i].
}
The Wick's law states that any higher-order correlation can be expressed by a function of two-point correlations.
In the fermionic case, Wick's law yields:
\eq{
\Tr[\rho \prod_{j\in J} c^\dagger_j \prod_{i\in I} c_i ]=\det[C_{I,J}]
}
for $\abs{I}=\abs{J}$, where $C_{I,J}$ is a submatrix of rows $I$ and columns $J$, and the products $\prod$ are taken in the increasing order .
Conversely, a state satisfying Wick's theorem with conservation of the particle number is a Gaussian state.

From any correlation matrix $C$ with $O\leq C\leq I$, we can reconstruct a Gaussian state $\rho(C)$ satisfying
\eqa{
\Tr[\rho(C)c^\dagger_jc_i]=C_{ij}.
}{rhoC-corr}
Precisely, diagonalizing $C=W\ {\rm diag}(\lmd_1, \cdots , \lmd_\ell) W^\dagger$ with $W=(\bsw^1, \cdots , \bsw^\ell)$, we first construct a fermion mode as $d_j=\sum_x {w^*}^j_x c_x$, and then we construct $\rho(C)$ as
\eqa{
\rho(C)=\prod_{j=1}^\ell [(1-\lmd_j)(1-d_j^\dagger d_j)+\lmd_j d_j^\dagger d_j]\sim \bigotimes_{j=1}^\ell \mx{1-\lmd_j&0 \\ 0& \lmd_j}.
}{rho-Bernoulli}
Here, in the rightmost expression, the matrix for $j$ represents the mode $j$. 
The above expression is another possible definition of Gaussian states.
It is easy to confirm that this $\rho(C)$ indeed satisfies \eref{rhoC-corr}.
From this expression, it is clear that a Slater states $\ket{K}$ and a Fock state $\ket{X}$ are Gaussian states.

We introduce an upper and lower bound on the trace norm on $\rho(C)$.
Let $\tau_\nu$ be a Bernoulli product state where each single fermion state is occupied with probability $\nu$.
This state serves as a Gibbs state in our later argument.
The trace norm between these two states is evaluated as
\eq{
\|\rho(C)-\tau_\nu \|_1=\sum_{\bsn\in \{0,1\}^\ell} \abs{\prod_j \lmd_j^{n_j} (1-\lmd_j)^{1-n_j}-\prod_j \nu^{n_j} (1-\nu)^{1-n_j}}.
}
Using Pinsker's inequality~\cite{Haybook-s}, we obtain a useful upper bound:
\eqa{
\|\rho(C)-\tau_\nu \|_1^2\leq 2D(\rho(C)||\tau_\nu)=2\sum_{j=1}\[ (1-\lmd_j)\ln \frac{1-\lmd_j}{1-\nu}+\lmd_j\ln \frac{\lmd_j}{\nu}\] \leq \frac2v \sum_j (\lmd_j-\nu)^2=\frac2v \Tr[(C-\nu I)^2].
}{Gauss-upper}

An important property of Gaussian states is that a reduced Gaussian state is also a Gaussian state.
This fact is directly confirmed by Wick's law, since a correlation function in a subsystem does not change under a partial trace.
We, however, remark that a classical mixture of Gaussian states is generally {\it not} a Gaussian state.
Thus, to examine diagonal ensembles, we cannot directly apply the above useful relations.

\subsection{Some relations in matrix analysis}

In this subsection, we introduce some relations in matrix analysis used in our proofs.

First is the Hadamard determinant inequality, stating that for any positive semi-definite matrix $M$, its determinant is bounded from above as
\eqa{
\det M\leq \prod_i M_{ii}.
}{Hadamard-1}
For any $n\times n$ matrix $A=(\bsa_1, \bsa_2, \ldots , \bsa_n)$, its Gram matrix $B=A^\dagger A$ is a positive-semidefinite matrix.
Applying the above Hadamard determinant inequality, we have
\eq{
\abs{\det A}^2=\det B \leq \prod_i \abs{\bsa_i}^2.
}
Its square root
\eqa{
\abs{\det A} \leq \prod_i \abs{\bsa_i}
}{Hadamard-2}
is also called as the Hadamard determinant inequality.

Second is is the principal minor expansion, computing the determinant of $I+M$ as
\eqa{
\det[I_\ell +M]=\sum_{r=0}^\ell \sum_{\substack{I\subset \{1,2,\ldots , \ell\}, \\ \abs{I}=r}}\det M_{I,I},
}{pme}
where $r\times r$ matrix $M_{I,I}$ is a submatrix of rows and columns $I$.

Third is the Cauchy-Binet formula, stating that an $m\times n$ matrix $A$ and an $n\times m$ matrix $B$ satisfy
\eqa{
\det [(AB)_{I,I'}]=\sum_{\substack{J\subset \{1,2,\ldots n\} \\ \abs{J}=r}}\det[A_{I,J}] \det[B_{J,I'}],
}{CB}
where $I$ and $I'$ are subsets of $\{1,2,\ldots ,m\}$ with $\abs{I}=\abs{I'}=r$.

\subsection{Asymptotic equivalence of the Gibbs state and a Bernoulli product state}\lb{s:G-B-equivalence}

We here show that the Gibbs state of the unperturbed spin Hamiltonian $H^{0,L}$ and a Bernoulli product state are asymptotically equivalent.
We denote the Gibbs state at inverse temperature $\beta$ and the Bernoulli product state with probability $p<\frac12$ by
\balign{
\sigma_\beta &:=\frac{e^{-\beta H^{0,L}}}{\Tr[e^{-\beta H^{0,L}}]}, \\
\tau_p&:=\bigotimes_{j=0}^{L-1}(p\ket{\up}\bra{\up}+(1-p)\ket{\down}\bra{\down})_j.
}

We decompose the Hamiltonian into the interaction term $J$ and the magnetization term $Z$ as $H^{0,L}=J+Z$.
Then, setting $\beta=\frac12 \ln \frac{1-p}{p}$, the relative entropy of the Bernoulli product state $\tau_p$ from the Gibbs state $\sigma_\beta$ is evaluated as
\eq{
D(\tau_p||\sigma_\beta)=\ln \Tr[\tau_pe^{-\beta J}]\leq \frac12 \beta^2 e^{\beta \|J\|}\Tr[\tau_p J^2]=o(1),
}
where we used $[J,Z]=0$ in the first equality and used $\Tr[J\tau_p]=0$ and the Taylor evaluation in the inequality.
Using Pinsker's inequality, we conclude that $\|\tau_p-\sigma_\beta\|_1$ is arbitrarily small in the large $L$.

\section{Convergence of diagonal ensemble to Gibbs state}\lb{s:d-t}

\subsection{Setting and claim}

Let $\omg_{X,A}$ be the reduced density matrix of the diagonal ensemble $\omg_X$ on $\ell$-site subsystem $A=\{0,1,\ldots , \ell-1\}$.
The ratio of the observed sites relative to the total system size $L$ is denoted by
\eq{
\gamma:=\frac{\ell}{L}.
}
We compare $\omg_{X,A}$ with a thermal state
\eq{
\tau_\nu=\bigotimes_x [(1-\nu)\ket{0}\bra{0}+\nu \ket{1}\bra{1}]_x
}
for three initial configurations $X$: an arbitrary configuration, a typical configuration from a Bernoulli product distribution, and the quadratic residual configuration.
Correspondingly, we have three different theorems:

\bthm{[Arbitrary initial configuration]\lb{t:d-t-arbitrary}
For any initial configuration $X$ with $0<\nu<1$ and $\gamma\leq \nu^2(1-nu)^2$, the trace-norm distance between the diagonal ensemble and the thermal state on subsystem $A=\{0,1,\ldots , \ell-1\}$ satisfies
\eq{
\|\omg_{X,A}-\tau_{\nu,A}\|_1^2\leq e^{\frac{\ell^3}{v^2L^2}}-1.
}
}

\tref{d-t-arbitrary} suggests that for any initial configuration $X$ and for any subsystem size $\ell$ satisfying $\lim_{L\to \infty} \frac{\ell}{L^{2/3}}=0$, the reduced diagonal ensemble $\omg_{X,A}$ converges to the reduced thermal state $\tau_{\nu,A}$.

\bthm{[Typical initial configuration]\lb{t:d-t-typical}
We sample the initial configuration $X$ from the Bernoulli product distribution with parameter $\rho$ ($0<\rho<1$).
Then, for any $e\gamma<1$, the average trace-norm distance between the diagonal ensemble and the thermal state on subsystem $A$ satisfies
\eq{
\bbE_X \|\omg_{X,A}-\tau_{\nu,A}\|_1^2 \leq \frac{e\gamma}{1-e\gamma}
}
with $\gamma=\frac{\ell}{L}$.
Thus, applying the Markov inequality, the probability that the above trace-norm distance is larger than $\delta$ is bounded from above as
\eq{
\bbP_X[ \|\omg_{X,A}-\tau_{\nu,A}\|_1>\delta] \leq \frac{e\gamma}{\delta^2(1-e\gamma)}.
}
}

\tref{d-t-typical} states that for any $\ell$ as satisfying $\lim_{L\to \infty} \frac{\ell}{L}=0$, a typical initial state $X$ accompanies the reduced diagonal ensemble $\omg_{X,A}$ converging to the reduced thermal state $\tau_{\nu,A}$.

Although \tref{d-t-typical} treats typical initial states, we can construct a concrete configuration which thermalizes in the subsystem satisfying $\lim_{L\to \infty} \frac{\ell}{L}=0$.
To construct this configuration, we employ the Legendre symbol $\( \frac xL\)$ for an odd prime $L$, which takes 1 if $x$ is {\it quadratic residue}, i.e., $x\neq 0$ and there exists $y$ such that
\eq{
x\equiv y^2 \mod L.
}
If such $y$ does not exists, this $x$ is quadratic nonresidue, and we assign the Legendre symbol $\( \frac xL\)$ to be $-1$.
For $x=0$, we assign $\( \frac xL\)=0$.
We introduce the quadratic residual configuration $X$ where site $x$ has a particle if and only if $x$ is quadratic residue (i.e., $\( \frac xL\)=1$).
The particle density of this configuration is $\nu=\frac{L-1}{2L}$.

\bthm{[Quadratic residual initial configuration]\lb{t:d-t-qr}
Let $L$ be an odd prime and set the quadratic residual configuration as the initial configuration.
Then, the trace-norm distance between the diagonal ensemble and the thermal state on subsystem $A$ satisfies
\eq{
\|\omg_{X,A}-\tau_{\nu,A}\|_1^2\leq \frac{z^2}{1-z}
}
with $z:=e\ell(\sqrt{L}+1)^2/(L^2-1)<1$.
}

In fact, this theorem is a special case of the following general bound.
Let $b(q)$ be the centered Fourier coefficient for a given initial configuration $X$
\eq{
b(q):=\frac1L \sum_{x=0}^{L-1} (1_X(x)-\nu)e^{2\pi ixq/L},
}
where $\nu=\abs{X}/L$.
For a given initial configuration $X$, we denote by $C:=\max_q \sqrt{L}\abs{b(q)}$.

\bthm{[General bound with maximum Fourier coefficient]\lb{t:d-t-Fourier}
The trace-norm distance between the diagonal ensemble and the thermal state on subsystem $A$ satisfies
\eq{
\|\omg_{X,A}-\tau_{\nu,A}\|_1^2\leq \frac{z^2}{1-z}
}
with $z:=e\ell C^2/\nu(1-\nu)L$.
}

\tref{d-t-qr} directly follows from \tref{d-t-Fourier}, since the Fourier coefficients of the quadratic residual configuration can be computed as
\eq{
\abs{b(q)}^2=\frac{L+1}{4L^2}
}
for $L\equiv 3 \mod 4$, and
\eq{
\abs{b(q)}^2=\frac{(\sqrt{L}\pm 1)^2}{4L^2}
}
for $L\equiv 1\mod 4$.
In both cases $b(q)$ behaves as $O(L^{-1/2})$ in the large $L$ regime, and thus for any $\ell$ as satisfying $\lim_{L\to \infty} \frac{\ell}{L}=0$, the reduced diagonal ensemble $\omg_{X,A}$ of the quadratic residual configuration converges to the reduced thermal state $\tau_{\nu,A}$.

We remark that Fourier coefficients of a typical configuration sampled from the Bernoulli product distribution follow
\eq{
\max_q \abs{b(q)}=O\(\sqrt{ \frac{\ln L}{L}}\) 
}
with high probability, and thus the direct application of \tref{d-t-Fourier} to a typical configuration leads to a slightly weaker result:
Thermalization is proven for subsystems only for $\ell=o(L/\ln L)$, not for $\ell =o(L)$.
To avoid this degradation, we directly use properties of the Bernoulli distribution and prove \tref{d-t-typical}.
This fact suggests that the quadratic residual configuration is {\it more random} than typical initial configurations.

\subsection{Preliminary treatment}

We first transform trace norm $\|\omg_{X,A}-\tau_{\nu,A}\|_1$ into another useful quantifier, $\chi$-divergence with respect to $\tau_{\nu,A}$ defined as
\eq{
\chi^2_\nu(\rho):=\Tr[\rho \tau^{-1}_{\nu ,A} \rho]-1,
}
which quantifies how close two quantum states, $\rho$ and $\tau_{\nu ,A}$, are to each other.
Using the H\"older's inequality $\|AB\|_1\leq \|A\|_2\|B\|_2$, we find that the $\chi$-divergence serves as an upper bound of the trace norm:
\balign{
\|\omg_{X,A}-\tau_{\nu,A}\|_1^2=&\|(\omg_{X,A}-\tau_{\nu,A}) \tau^{-1/2}_{\nu ,A}  \tau^{1/2}_{\nu ,A} \|_1^2 \nt \\
\leq& \|(\omg_{X,A}-\tau_{\nu,A}) \tau^{-1/2}_{\nu ,A}\|_2^2  \| \tau^{1/2}_{\nu ,A} \|_2^2 \nt \\
=&\Tr[(\omg_{X,A}-\tau_{\nu,A}) \tau^{-1}_{\nu ,A}(\omg_{X,A}-\tau_{\nu,A})]\Tr[\tau_{\nu ,A}] \nt \\
=&\chi^2_\nu(\omg_{X,A}).
}
Here we used $\Tr[\tau_{\nu ,A}] =\Tr[\omg_{X,A}]=1$.
Namely, vanishing $\chi$-divergence implies vanishing trace norm, and therefore in the following we evaluate $\chi^2_\nu(\omg_{X,A})$.

Let $\bsu_k$ is an $\ell$-dimensional vector defined as
\eq{
\bsu_k:=\mx{\frac{1}{\sqrt{L}} \\ \frac{1}{\sqrt{L}}e^{2\pi i k/L} \\ \frac{1}{\sqrt{L}}e^{4\pi i k/L} \\ \vdots \\ \frac{1}{\sqrt{L}}e^{2(\ell-1)\pi i k/L}},
}
which is the first $\ell$ entries of the $k$-th column vector of $F$.
The reduced correlation matrix to $A$ for $K$ can thus be expressed as
\eqa{
C^K_A:=\sum_{k\in K}A_k, \hspace{15pt} A_k:=\bsu_k\bsu_k^\dagger .
}{def-CK}
Since the diagonal ensemble is expressed as $\omg_{X,A}=\bbE_K \rho(C_A^K)$, the $\chi$-divergence is transformed into
\eq{
1+\chi^2_\nu(\omg_{X,A})=\Tr\[ \( \bbE_K \rho(C_A^K) \) \tau^{-1}_{\nu ,A} \( \bbE_H \rho(C_A^H)\) \] =\bbE_{K,H} \Tr \[\rho(C_A^K)  \tau^{-1}_{\nu ,A} \rho(C_A^H)\] .
}

Now we apply the Klich trace formula $\Tr[e^{\hat{A}}e^{\hat{B}}e^{\hat{C}}]=\det (I+e^Ae^Be^C)$~\cite{Kli03-s}, where $\hat{A}:=\sum_{x,y}c^\dagger_x A_{xy}c_y$ and the trace in the left-hand side is in the fermion sense.
Since both $\rho(C)$ and $\tau_{\nu, A}$ are exponential of quadratic forms as
\balign{
\rho(C)&=\det(I-C) \exp \[ \sum_{x,y} c^\dagger_x (\ln [C(I-C)^{-1}])_{xy}c_y\] , \\
\tau_{\nu, A}&=(1-\nu)^\ell \exp \[ \ln \frac{\nu}{1-\nu} \sum_x c^\dagger_xc_x\] ,
}
the Klish trace formula suggests
\balign{
\Tr \[\rho(C_A^K)  \tau^{-1}_{\nu ,A} \rho(C_A^H)\]=&(1-\nu)^{-\ell} \det(I-C_A^K)\det(I-C_A^H) \det \(I+\frac{1-\nu}{\nu}C_A^K(I-C_A^K)^{-1}C_A^H(I-C_A^H)^{-1}\) \nt \\
=&\det \[ I+\frac{(C_A^K-\nu I)(C_A^H-\nu I)}{\nu(1-\nu)}\].
}
Defining $T_K:=C_A^K-\nu I_{\ell}$, we arrive at a key relation
\eqa{
\|\omg_{X,A}-\tau_{\nu,A}\|_1^2\leq \chi^2_\nu(\omg_{X,A})=\bbE_{K,H}\det \[ I_\ell +\frac{T_KT_H}{v}\] -1,
}{diag-conv-key-common}
where we put
\eq{
v:=\nu(1-\nu).
}

\subsection{$\abs{A}=o(L^{2/3})$ for arbitrary initial state (proof of \tref{d-t-arbitrary})}

We shall bound the right-hand side of \eref{diag-conv-key-common}.
We first employ a matrix inequality
\eqa{
\abs{\det[I+Z]}\leq \exp \( {\rm Re}\Tr[Z]+\frac12 \|Z\|_2^2\) ,
}{diag-conv-M-ineq-1}
which follows from
\eq{
\ln \abs{\det(I+Z)}^2 =\ln \det (I+Z)(I+Z^\dagger) =\sum_i \ln \lmd_i \leq \sum_i (\lmd_i-1)=\Tr[(I+Z)(I+Z^\dagger)-I]=2{\rm Re}\Tr[Z]+ \|Z\|_2^2.
}
Here $\|\cdot \|_2$ is the Frobenius norm and $\lmd_1,\ldots , \lmd_\ell$ are eigenvalues of $(I+Z)(I+Z^\dagger)$.
Applying \eref{diag-conv-M-ineq-1}, we have
\eqa{
\bbE_{K,H}\det \[ I_\ell +\frac{T_KT_H}{v}\] \leq \bbE_{K,H}\exp \( \frac{1}{v} \Tr[T_KT_H]+\frac{1}{2v^2} \|T_KT_H\|_2^2\) .
}{gen-mid1}
Here, we used $ {\rm Re}\Tr[T_KT_H]=\Tr[T_KT_H]$ since both $T_K$ and $T_H$ are Hermitian.

Motivated by the identity $\ln \bbE e^Y=\frac12 {\rm Var} (Y)$ for a centered Gaussian random variable $Y$, we seek to control the right-hand side of the above relation through the variance of $\Tr[T_KT_H]$ and the magnitude of $\|T_KT_H\|_2^2$.
Although $T_KT_H$ is not a Gaussian random variable, we can pursue this strategy by comparison with Gaussian random variables.

Let
\eq{
\xi_k(K):=\bcases{
1& k\in K \\
0& k\notin K
}
}
be an indicator function, and set $\nu=\nu_X=\frac nL$.
Introducing auxiliary independent normal real Gaussian random variables $g_k$, we define
\eq{
G:=\frac{1}{\sqrt{2}}\sum_k g_k A_k=\frac{1}{\sqrt{2}}\sum_k g_k \bsu_k \bsu_k^\dagger.
}
Since $G$ is centered, this random matrix $G$ can be regarded as a Gaussian counterpart of the centered correlation function $T_K=C_A^K-\nu I$.
We also write $T_K$ by $T$ in case of no confusion.
We now state the following propositions on this Gaussian matrix $G$.

\bpro{\lb{t:lemma34}
For any $\ell\times \ell$ Hermitian matrix $J$ and a linear map $B$ from an $\ell \times \ell$ real Hermitian matrix to an $m$-dimensional real vector, we have
\eqa{
\bbE_K \exp\( \Tr[JT]+\frac12|BT|^2\) \leq \bbE_g \exp\( \Tr[JG]+\frac12|BG|^2\) .
}{l34}
}

When we apply $B$, we regard $T$ as an $\ell^2$-dimensional vector instead of an $\ell \times \ell$ matrix.
Under this interpretation, $B$ is a $m\times \ell^2$ matrix.

\bpro{\lb{t:lemma35}
For any $\ell\times \ell$ Hermitian matrix $H$ with $\|H\|_{\rm op}\leq 1$ and $\sqrt{\gamma }\leq v$, we have
\eqa{
\bbE_g \exp\( \frac 1v\Tr[HG]+\frac1{2v^2}\|HG\|_2^2\) \leq e^{\frac{\ell}{v^2L}\Tr H^2} .
}{l35}
}

\pref{lemma34} allows us to replace the correlation matrix $T$ by the Gaussian matrix $G$, and \pref{lemma35} computes a Gaussian-integral-type relation.
The proof of \pref{lemma34} follows a similar idea to the Hubbard-Stratonovich transformation.
We postpone the proofs of these propositions to \sref{technical}, and we here present the proof of \tref{d-t-arbitrary} with accepting these two propositions.

\bpf[Proof of \tref{d-t-arbitrary}]
We start with \eref{gen-mid1}.
Since $\|T_k\|\leq 1$ and $\gamma\leq v^2$, applying \pref{lemma34} and \pref{lemma35}, we have
\balign{
\bbE_{K,H}\exp \( \frac{1}{v}\Tr[T_KT_H]+\frac{1}{2v^2} \|T_KT_H\|_2^2\) 
\leq & \bbE_{K}\bbE_g\exp \( \frac{1}{v}\Tr[T_KG]+\frac{1}{2v^2} \|T_KG\|_2^2\)  \nt \\
\leq &\bbE_K \exp \( \frac{\gamma}{v^2} \Tr[T_K^2]\) .
}
Noting $\|A\|_2^2=\Tr[A^2]$ for a Hermitian matrix $A$, we further apply \lref{lemma34} with $B=(\sqrt{2\gamma}/v)I$ and $J=O$ and find
\eq{
\bbE_K \exp \( \frac{\gamma}{v^2} \Tr[T_K^2]\)  \leq \bbE_g \exp \(  \frac{\gamma}{v^2} \Tr[G^2]\) =\bbE_g \exp \( \frac12 \bsg^\top M' \bsg\) =\frac{1}{\sqrt{\det (I_L-M')}}
}
with
\eq{
M'_{kk'}= \frac{\gamma}{v^2}  \Tr[A_kA_{k'}].
}
Here we used $\|M'\|=\frac{\gamma^2}{v^2}\leq \frac12$.

We notice 
\eqa{
-\frac12 \ln \det (I_L-M)\leq \Tr[M],
}{arbitrary-last-ineq}
which follows from an elementary inequality $-\ln (1-x)\leq 2x$ for $0\leq x\leq \frac12$ applied to each eigenvalues of $M$.
Using this inequality, we arrive at
\eq{
\frac{1}{\sqrt{\det (I_L-M')}}\leq \exp \Tr[M']=\exp \( \frac{\gamma}{v^2}\sum_k \Tr[A_k^2]\) = \exp\( \frac{\gamma^2}{v^2}\sum_k \Tr[A_k]\) =e^{\frac{\ell \gamma^2}{v^2}},
}
which is the desired bound:
\eqa{
\|\omg_{X,A}-\tau_{\nu,A}\|_1^2\leq \chi_\nu^2(\omg_{X,A})\leq \bbE_{K,H}\exp \( \frac{1}{v} \Tr[T_KT_H]+\frac{1}{2v^2} \|T_KT_H\|_2^2\)-1 \leq e^{\frac{\ell \gamma^2}{v^2}}-1.
}{arbitrary-fin}
\epf

\subsection{$\abs{A}=o(L)$ for typical initial states (proof of \tref{d-t-typical})}

\bpf[Proof of \tref{d-t-typical}]
We start with \eref{diag-conv-key-common}.
In this setting, the density $\nu=\frac nL$ is replaced by the average density $\rho$.
The parameter $v$ is also set as $v=\rho(1-\rho)$.
We remark that the average $\bbE_K$ is implicitly depends on the initial configuration $X$.

Using the principal minor expansion \eqref{pme} and the Cauchy-Binet formula \eqref{CB}, we compute the right-hand side of \eref{diag-conv-key-common} as
\balign{
\|\omega_{X,A}-\tau_{\rho,A}\|_1^2\leq\chi_\rho^2(\omega_{X,A})=& \bbE_{K,H}\det \[ I_\ell +\frac{T_KT_H}{v}\] -1 \nt \\
=& \sum_{r=1}\frac{1}{v^r} \sum_{\substack{I\subset A \\ \abs{I}=r }} \bbE_{K,H}\det[(T_KT_H)_{I,I}] \nt \\
 =& \sum_{r=1}\frac{1}{v^r} \sum_{\substack{I,J\subset A \\ \abs{I}=\abs{J}=r }} \bbE_{K,H}\det[(T_K)_{I,J}]\det[(T_H)_{J,I}] \nt \\
=& \sum_{r=1}\frac{1}{v^r} \sum_{\substack{I,J\subset A \\ \abs{I}=\abs{J}=r }}\abs{ \bbE_{K}\det[(T_K)_{I,J}]}^2. \lb{typ-qrstart1}
}

We shall rewrite the summand in terms of the Fourier matrix $F$.
To this end, we introduce the particle occupation operator 
\eq{
\zeta_x(X):=\bcases{
1& x\in X \\
0& x\notin X
},
}
and its deviation from its average
\eq{
\eta_x(X)=\zeta_x(X)-\rho.
}
Using the Cauchy-Binet formula \eqref{CB} twice, the term $\bbE_{K}\det[(T_K)_{I,J}]=\bbE_K[(F\diag (\xi_k-\rho)F^\dagger)_{I,J}]$ is computed as
\eqa{
\bbE_{K}\det[(T_K)_{I,J}]=\sum_{S: \abs{S}=r}\det[F_{I,S}]\det[F_{J,S}]^* \bbE_K \prod_{k\in S}(\xi_k-\rho)=\sum_{S: \abs{S}=r}\det[F_{I,S}]\det[F_{J,S}]^* \sum_{R: \abs{R}=r}\abs{\det [F_{R,S}]}^2\prod_{x\in R}\eta_x.
}{typ-qrstart2}
In the last equality, we used $\bbE_K \prod_{k\in S}(\xi_k-\rho)=\det[(F^\dagger \diag(\eta_x)F)_{S,S}]$, which follows from $\bbE_K \prod_{k\in S}\xi_k=\det[ (F^\dagger P_XF)_{S,S}]$.
This relation is obtained from \eref{l21} with $z_k=1+s_k$, where we compare the coefficients of $\prod_{k\in S}s_k$.
Noting
\eq{
\bbE_X\[ \prod_{x\in R}\eta_x \prod_{x'\in R'}\eta_{x'}\] =\bcases{
v^r& R=R' \\
0& R\neq R'
}
}
and combining relations obtained above, we have an expression of the averaged $\chi$-divergence in terms of $F$:
\eqa{
\bbE_X \chi_\rho^2(\omega_{X,A})=\sum_{r=1}\sum_{\substack{I,J\in A \\ \abs{I}=\abs{J}=r }} \sum_{R: \abs{R}=r} \abs{ \sum_{S: \abs{S}=r}\det[F_{I,S}]\det[F_{J,S}]^* \abs{\det[F_{R,S}]}^2}^2.
}{typ-mid1}

Using the orthogonality
\eq{
\sum_{J: \abs{J}=r} (\det F_{J,S})^* \det F_{J,S'} = \det [ (F^*F)_{S,S'}]=\delta _{S,S'},
}
We have a useful relation
\balign{
\sum_{\substack{I,J\in A \\ \abs{I}=\abs{J}=r }} \abs{ \sum_{S: \abs{S}=r}a_S\det[F_{J,S}]^*}^2 \leq\sum_{I\in A : \abs{I}=r }\sum_{J: \abs{J}=r}   \abs{ \sum_{S: \abs{S}=r}a_S\det[F_{J,S}]^*}^2 =\sum_{I\in A : \abs{I}=r }\sum_{S: \abs{S}=r}\abs{a_S}^2.
}
With setting $a_S=\abs{\det[F_{R,S}]}^2\det[F_{I,S}]$ in the above relation, the summand in the right-hand-side of  \eref{typ-mid1} is computed and we have
\eqa{
\bbE_X \chi_\rho^2(\omega_{X,A}) \leq \sum_{r=1}^\ell \sum_{I\in A : \abs{I}=r }\sum_{\substack{R, S \\ \abs{R}=\abs{S}=r}}\abs{\det[F_{R,S}]}^4 \abs{\det[F_{I,S}]}^2.
}{typ-mid2}
Two terms in the summand can be evaluated as follows.
First, since any matrix element of $F$ has its absolute value $1/\sqrt{L}$, the Hadamard determinant inequality \eqref{Hadamard-2} suggests 
\eq{
\abs{\det[F_{R,S}]}^2\leq \abs{\sqrt{\frac{r}{L}}^r}^2=\( \frac{r}{L}\)^r.
}
Second, the Cauchy-Binet formula \eqref{CB} suggests
\eq{
\sum_{R: \abs{R}=r}\abs{\det[F_{R,S}]}^2=\det[(F^\dagger F)_{S,S}]=1.
}
The same calculation holds for $\sum_{S: \abs{S}=r}\abs{\det[F_{I,S}]}^2$.
Substituting these two relations into \eref{typ-mid2}, we have the desired inequality
\balign{
\bbE_X \|\omega_{X,A}-\tau_{\rho,A}\|_1^2\leq \bbE_X \chi_\rho^2(\omega_{X,A}) \leq \sum_{r=1}^\ell \sum_{I\in A : \abs{I}=r }\( \frac{r}{L}\)^r = \sum_{r=1}^\ell \mx{ \ell \\ r} \( \frac{r}{L}\)^r \leq \sum_{r=1}^\ell \( e\gamma\) ^r \leq \frac{e\gamma}{1-e\gamma}
}
where we used the relation $\mx{m\\ n}\leq (em/n)^n$.
\epf

\subsection{$\abs{A}=o(L)$ for quadratic residue configuration}

As explained, it suffices to prove \tref{d-t-Fourier}.

\bpf[Proof of \tref{d-t-Fourier}]
We start with \eref{typ-qrstart1} with substituting the first equality of \eref{typ-qrstart2}:
\eqa{
\chi_\nu^2(\omega_{X,A})=\sum_{r=1}^\ell \frac{1}{v^r} \sum_{\substack{I,J\in A \\ \abs{I}=\abs{J}=r }} \abs{\sum_{S: \abs{S}=r}\det[F_{I,S}]\det[F_{J,S}]^* \bbE_K \prod_{k\in S}(\xi_k-\nu)}^2.
}{qr-start}
Using matrix $B$ defined as $B_{k,k'}:=b(k'-k)$, the last term is computed as
\eq{
\bbE_K \prod_{k\in S}(\xi_k-\nu)=\det[(F^\dagger (P_X-\nu I_L)F)_{S,S}]=\det[B_{S,S}]\leq \(\sqrt{r-1}\frac{C}{\sqrt{L}}\)^r.
}
In the last inequality, we used the Hadamard determinant inequality \eqref{Hadamard-2} and $B_{k,k}=b(0)=0$ for all $k$.
In addition, the Cauchy-Binet formula \eqref{CB} suggests
\eq{
\sum_{S: \abs{S}=r}\det[F_{I,S}]\det[F_{J,S}]^*=\det[(FF^\dagger)_{I,J}]=\delta_{I,J}.
}

Substituting them into \eref{qr-start} and using $\mx{m\\ n}\leq (em/n)^n$, we arrive at
\eq{
\chi_\rho^2(\omega_{X,A})\leq \sum_{r=2}^\ell \mx{\ell \\ r} \( \frac{(r-1)C^2}{vL}\) ^r \leq \sum_{r=2}^\ell \( \frac{e\ell (r-1)C^2}{rvL}\) ^r \leq \frac{z^2}{1-z}
}
with $z:=\frac{e\ell C^2}{vL}=eC^2\frac{\gamma}{v}$.
\epf


\subsection{Tightness of $\abs{A}=o(L^{2/3})$}

We here demonstrate that the obtained scaling $\ell=o(L^{2/3})$ in \tref{d-t-arbitrary} is tight.

\bthm{[Tightness of $\abs{A}=o(L^{2/3})$ for arbitrary initial states]\lb{t:2/3-tight}
For any $c>0$, there exists an initial configuration $X$ such that 
\eq{
\liminf_{L\to \infty}\|\omg_{X,A}-\tau_{\nu,A}\|_1> 0
}
with $\abs{A}\leq \lceil cL^{2/3}\rceil$.
}

\bpf
For even $L$, we set our initial configuration as $X:=\{ 0,2,4,\ldots , L-2\}$, where $n=L/2$, $\nu=1/2$, and $v=\nu(1-\nu)=1/4$.
For odd $L$, we set our initial configuration as $X:=\{ 0,2,4,\ldots , L-1\}$, where $n=(L+1)/2$, $\nu=(L+1)/2L$, and $v=(L^2-1)/4L^2$.
We set $\ell$ as the largest even number satisfying $\ell\leq \lceil cL^{2/3}\rceil$ ($\ell$ is one of $\lceil cL^{2/3}\rceil$ or $\lceil cL^{2/3}\rceil-1$).

In the following, for brevity we abbreviate $\omg_{X,A}$ and $\tau_{\nu,A}$ as $\omg$ and $\tau$, and their expectation values $\Tr[\omg_{X,A} f]$ and $\Tr[\tau_{\nu,A}f]$ as $\la f\ra_\omg$ and $\la f \ra_\tau$, respectively.
The Schwarz inequality suggests that for any observable $O$ on $A$ with eigenvalues $\{o_i\}$ satisfies
\eq{
(\la O\ra_\omg-\la O\ra_\tau)^2 =\( \sum_i o_i (p_i-q_i)\)^2 \leq \( \sum_i o_i^2 (p_i+q_i)\) \( \sum_i \frac{(p_i-q_i)^2}{p_i+q_i}\) \leq (\la O^2\ra_\omg +\la O^2\ra_\tau)\|\omg_{X,A}-\tau_{\nu, A}\|_1,
}
where $p_i$ and $q_i$ are probability distributions the probabilities of obtaining outcome $o_i$ when measuring the observable $O$ in the states $\omg_{X,A}$ and $\tau_{\nu, A}$, respectively.
Thus, to show $\|\omg_{X,A}-\tau_{\nu, A}\|_1\neq 0$, it suffices to construct an observable $O$ on $A$ satisfying
\eqa{
\liminf_{L\to \infty}\frac{(\la O\ra_\omg-\la O\ra_\tau)^2 }{\la O^2\ra_\omg +\la O^2\ra_\tau}>0.
}{O-desire}
Below, we explicitly construct a desired $O$.

Let $\ce_k$ and $\co_k$ be the fermion operator on even and odd sites of $A$ with wave number $k$ defined as
\balign{
\ce_k&:=\sqrt{\frac{2}{\ell}}\sum_{x=0}^{\ell/2-1}e^{4\pi i k x/\ell}c_{2x}, \\
\co_k&:=\sqrt{\frac{2}{\ell}}\sum_{x=0}^{\ell/2-1}e^{4\pi i k x/\ell}c_{2x+1},
}
which serve as an orthogonal fermion basis on $A$.
We define the corresponding number operators $\ne_k:=\ced_k\ce_k$ and $\no_k:=\cod_k\co_k$.
Using them, we construct the observable $O$ as
\balign{
O:= \sum_{k=0}^{\ell/2-1} O_k, \hspace{15pt} O_k:=-\frac1v (\ne_k-\nu)(\no_k-\nu).
}
We shall show
\balign{
\la O\ra_\omg-\la O\ra_\tau=&\bcases{\frac{\ell^2+2}{3L} & \text{ even } L, \\
\frac{(\ell^2+2)(L-\ell/2)}{3(L^2-1)} & \text{odd } L,
} \lb{O-ave}\\
\la O^2\ra_\omg +\la O^2\ra_\tau \leq& \ell e^{\ell^3/2v^2L^2}+\frac{\ell}{2}, \lb{O-var}
}
which clearly fulfills \eref{O-desire} for $\ell\geq c{L}^{2/3}$.
Note that since $\tau$ is an independent Bernoulli distribution in any orthogonal basis, we easily have
\eq{
\la O\ra_\tau=0, \hspace{15pt} \la O^2\ra_\tau = \frac{\ell}{2},
}
and thus our remaining task is to compute $\la O\ra_{\omg_{X,A}}=\la O\ra_{\omg_X}$ and $\la O^2\ra_{\omg_{X,A}}=\la O^2\ra_{\omg_X}$.

Consider an operator
\eq{
Z_d:=\frac1L \sum_k (n_k-\nu)e^{2\pi i kd/L}=\frac1L \sum_i c^\dagger_i c_{i+d}-\nu \delta_{d,0},
}
where $n_k$ is a number operator for mode $k$.
Using this, we can show that $t_d:=\frac1L \sum_k (\xi_k-\nu)e^{2\pi i kd/L}$ introduced in \eref{def-t} in the main text is orthogonal with different $d'(\neq d)$ in terms of $\bbE_K$:
\eq{
\bbE_K[t_dt_{d'}^*]=\braket{X|Z_{d'}^\dagger Z_d|X}=\delta_{d,d'}\frac{n-\abs{X\cap (X+d)}}{L^2}.
}
Here, $\abs{X\cup (X+d)}$ is overlap of $X$ by itself under $d$-site shift.
The right-hand side, which we denote by $S_d$, can be computed as
\eq{
S_d:=\frac{n-\abs{X\cap (X+d)}}{L^2}=\bcases{
0& \text{ even } d \\
\frac{1}{2L}& \text{ odd } d
}
}
for even $L$, and
\eq{
S_d:=\frac{n-\abs{X\cap (X+d)}}{L^2}=\bcases{
\frac{\abs{d}}{2L^2}& \text{ even } d \\
\frac{L-\abs{d}}{2L^2}& \text{ odd } d
}
}
for odd $L$.

Using Wick's law, the expectation value of $O_k$ for each energy eigenstate $\ket{K}$ is calculated as
\eq{
\la O_k\ra_K=-\frac1v \det \mx{a_k&b_k \\ b^*_k&a_k}=\frac1v (\abs{b_k}^2-a_k^2),
}
where we defined
\balign{
a_k&:=\sum_{d=-(\ell/2-1)}^{\ell/2-1} \frac{\ell-2\abs{d}}{\ell}e^{4\pi i kd/\ell}t_{2d}, \\
b_k&:=\sum_{d=-(\ell/2-1)}^{\ell/2-1} \frac{\ell-2\abs{d}}{\ell}e^{4\pi i kd/\ell}t_{2d-1}.
}
Owing to the orthogonality of $t_d$, we have
\eq{
\la O\ra_\omg =\frac1v \sum_k \bbE_K[\abs{b_k}^2-a_k^2]=\frac{2}{v\ell}\sum_{d=-(\ell/2-1)}^{\ell/2-1} \(\frac{\ell}{2}-\abs{d}\)^2 (S_{2d-1}-S_{2d})=\bcases{
\frac{\ell^2+2}{3L} & \text{ even } L, \\
\frac{(\ell^2+2)(L-\ell/2)}{3(L^2-1)} & \text{ odd } L
}
}

We next compute $\la O^2\ra_\omg$.
Using Schwarz inequality and \eref{arbitrary-fin}, we have an upper bound of $\la O^2\ra_\omg$:
\eq{
\la O^2\ra_\omg=\Tr[\omg \tau^{-1/2} \tau^{1/2}O^2]\leq \sqrt{\Tr[\omg \tau^{-1}\omg]\Tr[\tau O^4]}\leq e^{\ell^3/2v^2L^2}\sqrt{\la O^4\ra_\tau}.
}
Since $\ne_k$ and $\no$ take 0 or 1, $\la \ne_k\ra_\tau=\la \no_k\ra_\tau=\nu$, and each $O_k$ is independent in the Gibbs state $\tau$, we have
\eq{
\la O_k\ra_\tau=0, \hspace{15pt} \la O_k^2\ra_\tau=1, \hspace{15pt} \la O_kO_{k'}\ra_\tau=0
}
for $k\neq k'$
In addition, its operator norm is bounded by
\eq{
\| O_k\|\leq 2.
}
Using them, $\la O^4\ra_\tau$ is evaluated as
\eq{
\la O^4\ra_\tau=\sum_k \la O_k^4\ra_\tau +3\sum_{k \neq k'}\la O_k^2\ra_\tau \la O_{k'}^2\ra_\tau \leq \frac{\ell}{2}\|O_k\|^2\la O_k^2\ra_\tau+3\frac{\ell}{2}\(\frac{\ell}{2}-1\)\leq \ell^2.
}
which leads to the desired relation \eqref{O-var}.

\epf

\subsection{Technical proofs (Proofs of \pref{lemma34} and \pref{lemma35})}\lb{s:technical}

In this subsection, we present the proofs of \pref{lemma34} and \pref{lemma35}.
To prove \pref{lemma34}, we further introduce useful lemmas.

Let $V$ be a $n\times L$ matrix which is a submatrix of $F$ of rows $X$. 
We have $VV^\dagger =I_n$ and introduce an $L\times L$ matrix $P:=V^\dagger V=F^\dagger P_XF$ representing the projection onto $X$ in the $k$-space, where $P_X$ is the projection operator onto the support of $X$.

\blm{\lb{t:lemma21}
For any $z_k$, we have
\eqa{
\bbE_K \prod_{k\in K} z_k=\det [ I_L +\diag (z_k-1)P].
}{l21}
}

\bpf
We first notice
\eqa{
\bbE_K \prod_{k\in K} z_k=\sum_K \abs{\det F_{X,K}}^2 \prod_{k\in K} z_k=\sum_K \det F_{X,K} \det F_{X,K}^\dagger \prod_{k\in K} z_k =\det [V \diag(z_k) V^\dagger].
}{l21-mid1}
The $n\times n$ matrix in the determinant reads
\eq{
V \diag(z_k) V^\dagger= I_n +V\diag (z_k-1)V^\dagger.
}
and thus, applying the Sylvester's determinant identity we arrive at
\eq{
\det[I_n +V\diag (z_k-1)V^\dagger]= \det[I_L +\diag (z_k-1)V^\dagger V]=\det [ I_L+\diag (z_k-1)P].
}
\epf

\blm{\lb{t:lemma31}
For any real values $a_k$, we have
\eqa{
\bbE_K \exp\( \sum_k a_k(\xi_k-\nu)\) \leq \exp \( \frac14 \sum_k a_k^2\) .
}{lemma31-ineq}
}

Note that \lref{lemma31} can be written as
\eqa{
\bbE_K \exp\( \sum_k a_k(\xi_k-\nu)\) \leq \exp \( \frac14 \sum_k a_k^2\) =\bbE_g \exp \( {\frac{1}{\sqrt{2}}\sum_k a_kg_k}\),
}{l31-another}
and thus this lemma allows us to replace $\xi_k-\nu$ by Gaussian random variables $g_k$.

\bpf
We decompose $\{a_k\}_k$ into positive and negative values $a_k^+$ and $a_k^-$.
We set $a_k^+=0$ if $a_k\leq 0$ and $a_k^-=0$ if $a_k\geq 0$.
Correspondingly, we decompose the exponents in the left-hand side of \eref{lemma31-ineq} as
\eq{
Y_+:=\sum_{k: a_k>0} a_k(\xi_k-\nu)=\sum_{k} a_k^+(\xi_k-\nu), \hspace{15pt}
Y_-:=\sum_{k: a_k<0} a_k(\xi_k-\nu)=\sum_{k} a_k^-(\xi_k-\nu).
}
The Schwarz inequality suggests
\eqa{
\bbE_K \exp\( \sum_k a_k(\xi_k-\nu)\) =\bbE_K e^{Y_+}e^{Y_-}\leq \sqrt{(\bbE_K e^{2Y_+})(\bbE_K e^{2Y_-})}.
}{l31-mid1}
Since $Y_+$ and $Y_-$ can be treated similarly, below we shall evaluate $\bbE_K e^{2Y_+}=\bbE_K \exp \sum_{k: a_k>0} 2a_k(\xi_k-\nu)$.

We apply \lref{lemma21} with $z_k=e^{2a_k^+}$ and have
\balign{
\bbE_K \exp \( \sum_{k} 2a_k^+\xi_k\) =\det [I_L+ \diag( e^{2a_k^+}-1)P]=\det [I_L+ \diag( \sqrt{e^{2a_k^+}-1})P\diag( \sqrt{e^{2a_k^+}-1})].
}
Since the last matrix in the determinant is positive definite, using the Hadamard determinant inequality \eqref{Hadamard-1}, we obtain
\eq{
\bbE_K \exp \( \sum_{k} 2a_k^+\xi_k\) \leq \prod_k [1+(e^{2a_k^+}-1)P_{kk}]=\prod_k (1-\nu+\nu e^{2a_k^+}).
}
Here we used $P_{kk}=\frac{\abs{X}}{L}=\nu$, which follows from the flatness of the Fourier matrix.
We thus arrive at
\eq{
\ln \bbE_K e^{2Y_+}=\ln \bbE_K \exp\( \sum_k 2a_k^+ (\xi_k-\nu)\) \leq \sum_k \ln(1-\nu +\nu e^{2a_k^+})-2\nu a_k^+ \leq \frac12 \sum_k (a_k^+)^2,
}
where in the last inequality we used an elementary inequality $\ln(1-\nu +\nu e^{2a})-2\nu a\leq \frac{a^2}{2}$.

The same argument holds for $a_k^-$, which yields $\ln \bbE_K e^{2Y_-}\leq \frac12 \sum_k a_k^-$.
Plugging them into \eref{l31-mid1}, we arrive at the desired result.
\epf

\bpf[Proof of \pref{lemma34}]
Let $\bsz$ be an $m$-dimensional normal Gaussian vector drawn from $N(0,1)^m$.
Using $\bbE_z e^{\la \bsz, \bsy\ra}=e^{|\bsy|^2/2}$, the left-hand side of \eref{l34} is transformed into
\eqa{
\bbE_K e^{\Tr[JT]+\frac12|BT|^2} =\bbE_K\bbE_z  \[e^{ \Tr[JT]} e^{\la \bsz, BT\ra} \] = \bbE_K \bbE_z e^{\Tr[(J+B^*\bsz)T]},
}{l34-mid1}
where $B^*$ is the adjoint of $B$ satisfying $\la \bsz, BT\ra=\Tr[\bsz^\top BT]=\Tr[(B^*\bsz)T]$.
Precisely, $B^*$ is an $\ell^2\times m$ matrix, and we regard the obtained $\ell^2$-dimensional vector $B^*\bsz$ as an $\ell\times \ell$ Hermitian matrix.

Now we apply \lref{lemma31} (\eref{l31-another}) with setting $a_k=\Tr[(J+B^*\bsz)A_k]$, which leads to
\eq{
 \bbE_K \bbE_z e^{\Tr[(J+B^*\bsz)T]}\leq  \bbE_g \bbE_z e^{\Tr[(J+B^*\bsz)G]}.
}
Applying the same assertion as \eref{l34-mid1}, we find
\eq{
\bbE_g \bbE_z e^{\Tr[(J+B^*\bsz)G]}=\bbE_g e^{\Tr[JG]+\frac12 |BG|^2},
}
which completes the proof.
\epf

\bpf[Proof of \pref{lemma35}]
The terms on the exponent in \eref{l35} are computed as
\balign{
\Tr[HG]=&\frac{1}{\sqrt{2}}\sum_k g_k\Tr[HA_k] \\
\|HG\|_2^2=&\frac12 \sum_{k,k'}g_kg_{k'}\Tr[A_{k}H^2A_{k'}],
}
and thus by defining $b_k:=\frac{1}{\sqrt{2}v}\Tr[HA_k]$ and $M_{k,k'}:=\frac{1}{2v^2}{\rm Re}\Tr[A_{k}H^2A_{k'}]$, the left-hand side of \eref{l35} reads
\eq{
\bbE_g e^{\bsb^\top \bsg +\frac12 \bsg^\top M\bsg}.
}
Here, we consider only the real part of $\Tr[A_{k}H^2A_{k'}]$, since its imaginary part vanishes due to the symmetry of $k$ and $k'$.
This Gaussian integral can be computed explicitly as
\eqa{
\bbE_g e^{\bsb^\top \bsg +\frac12 \bsg^\top M\bsg}=\frac{1}{\sqrt{\det (I_L-M)}}e^{\frac12 \bsb^\top (I_L-M)^{-1}\bsb}.
}{l35-mid}

Recalling $A= \bsu_k\bsu_k^\dagger$, we rewrite $M$ as
\eq{
M=\frac{1}{2v^2}{\rm Re} ((W^\dagger H^2W)\circ (W^\dagger W)^*),
}
where an $\ell \times L$ matrix $W=(\bsu_0,\ldots , \bsu_L)$ is a submatrix of $F$ of rows $A$, and $\circ$ represents the Hadamard product ($(A\circ B)_{ij}=A_{ij}B_{ij}$).
Using $0\leq H^2\leq I_\ell$, which follows from $\|H\|\leq 1$, and the fact that $W^\dagger W$ is a projection operator, we have 
\eq{
0\leq W^\dagger H^2W\leq W^\dagger W\leq I_L.
}
Applying the Schur product theorem ($0\leq A,B$ implies $0\leq A\circ B$), we arrive at
\eq{
0\leq (W^\dagger H^2W)\circ (W^\dagger W)^* \leq I_L \circ (W^\dagger W)^* =\gamma I_L,
}
where in the last equality we used $(W^\dagger W)_{kk}=\abs{\bsu_k}^2=\gamma $ for all $k$.
Note that the above inequality still holds by taking only its real part.

By assumption $v\geq \sqrt{\gamma }$, we have an important bound on $M$:
\eq{
0\leq M\leq \frac12 I_L.
}
Hence, the righ-hand side of \eref{l35-mid} is evaluated as
\eq{
\frac{1}{\sqrt{\det (I_L-M)}}e^{\frac12 \bsb^\top (I_L-M)^{-1}\bsb}\leq e^{\Tr M} e^{\abs{\bsb}^2}\leq e^{\frac{\gamma}{2v^2}\Tr H^2}e^{\frac{\gamma}{2v^2}\Tr H^2}=e^{\frac{\gamma}{v^2}\Tr H^2},
}
which is the desired result.
In the first inequality, we used \eref{arbitrary-last-ineq}.
In the second inequality, we used $\sum_k \Tr[A_kH^2A_k]=\gamma \Tr[H^2\sum_k A_k]=\gamma \Tr[H^2]$ and $\abs{\bsb}^2=\frac{1}{2v^2}\sum_k (\bsu_k^\dagger H\bsu_k)^2\leq \frac{1}{2v^2}\sum_k \abs{\bsu_k}^2\abs{H\bsu_k}^2=\frac{\gamma}{2v^2}\Tr[H^2]$.
\epf

\section{Short proof of subsystem thermalization for $\abs{A}=o(L^{1/2})$ without perturbation term $V^L$}\lb{s:short}

We here present a short proof of subsystem thermalization in subsystem $A$ from an arbitrary computational basis state in the case of $\abs{A}=o(L^{1/2})$.
Although this result is weaker than \tref{main-arbitrary-m}, the proof presented below is much simpler than the proof for \tref{main-arbitrary-m}.
In addition, this result does not rely on the perturbation term $V^L$, and thus this proof serves as the proof of subsystem thermalization in the genuine free fermion system with phase twist, $H^{0,L}$.

In the following proof, we assume the absence of degeneracy and resonance in a single fermion state.
We emphasize that we do not assume the absence of degeneracy and resonance of many fermion states.
These conditions are fulfilled with only suitable phase twist $\theta_L$ and odd prime $L$, and the perturbation term $V^L$ is unneeded.
Let
\eq{
\Gamma_{kl}:=\braket{X|c^\dagger_kc_l|X}
}
be the correlation matrix of momentums, where $c_k$ is an annihilation operator of a single fermion state with momentum $k$.
Denoting by $\ep_k$ the energy of a single fermion energy eigenstate with momentum $k$, the spatial correlation matrix at time $t$ reads
\eq{
C_{xy}(t)=\frac1L \braket{X|e^{iHt}\( \sum_ke^{-2\pi ikx/L}c^\dagger_x\) \( \sum_l e^{2\pi ily/L}c_y\) e^{-iHt}|X}= \frac1L \sum_{k,l}e^{2\pi i(ly-kx)/L}e^{i(\ep_k-\ep_l)t}\Gamma_{kl}.
}
Using the absence of degeneracy and resonance in single fermion states, the long-time average of $C_{xy}(t)$ becomes
\eq{
\overline{C_{xy}}=\frac1L \sum_k e^{2\pi ik(y-x)/L}\Gamma_{kk}=\frac1L \( \sum_k \Gamma_{kk}\) \delta_{xy}=\nu \delta_{xy},
}
and the long-time average of $(C_{xy}(t)-\nu\delta_{xy})^2$ becomes
\eq{
\overline{\abs{C_{xy}(t)-\nu\delta_{xy}}^2}=\frac1{L^2} \sum_{k,l, k',l'}\overline{ e^{2\pi i[(l+l')y-(k+k')x]/L}e^{i(\ep_k+\ep_{k'}-\ep_l-\ep_{l'})t}\Gamma_{kl}\Gamma^*_{k'l'}}-\nu^2 \delta_{xy}=\frac1{L^2} \sum_{k\neq l}\abs{\Gamma_{kl}}^2=\frac{v}{L}
}
with $v=\nu(1-\nu)$.
Here, we used $\Gamma_{kk}=\nu$ and $\sum_{k,l}\Gamma_{kl}\Gamma_{lk}=\Tr[\Gamma^2]=\Tr[\Gamma]=n$.
Using \eref{Gauss-upper}, we arrive at
\eq{
\( \overline{\|\rho_{X,A}(t)-\tau_{\nu,A}\|_1}\) ^2\leq  \overline{\|\rho_{X,A}(t)-\tau_{\nu,A}\|_1^2} \leq \frac{2}{v}\overline{\Tr[(C_A(t)-\nu I_\ell)^2]}=\frac{2}{v}\sum_{x,y\in A}\overline{(C_{xy}(t)-\nu\delta_{xy})^2}=\frac{2\ell^2}{L},
}
whose right-hand side converges to zero in the large $L$ limit for $\ell=o(L^{1/2})$.

\section{Weak ETH}\lb{s:weakETH}

We here consider uniform sampling of all possible momentum set $K$ with $\abs{K}=n$ and examine whether $\ket{K}$ is thermal on subsystem $A=\{0,1,\ldots , \ell-1\}$.
We say that this system satisfies the weak ETH with respect to subsystem $A$ if the reduced density matrix of a randomly chosen energy eigenstate on subsystem $A$ converges in probability to the reduced Gibbs state in trace norm as $L\to \infty$.
Namely, expressing the infinite temperature Gibbs state with $n$ particles as $\Omega_n$, for any $\ep>0$ we have
\eq{
\lim_{L\to \infty} \bbP_K [ \| \ket{K}\bra{K}_A-\Omega_{n,A}\|_1>\ep]=0.
}
We note that since the uniform distribution with fixed particle number $\Omega_n$ and Bernoulli product distribution $\tau_\nu$ is indistinguishable in subsystem $A$ with $\abs{A}=o(L)$, in the following we compare $\rho_{K,A}$ with $\tau_{\nu,A}$ with $\nu=\frac{n}{L}$ instead of $\Omega_{n,A}$.

\subsection{Validity of weak ETH for $\abs{A}=o(L^{1/2})$}

Since $\ket{K}$ is a Slater determinant state, its reduced state $\ket{K}\bra{K}_A$ is also a Gaussian state.
Using \eref{Gauss-upper}, the trace norm between $\ket{K}\bra{K}_A$ and $\tau_{\nu,A}$ is bounded by the off-diagonal elements of the correlation matrix
\eqa{
\| \ket{K}\bra{K}_A -\tau_{\nu,A}\|_1^2\leq 2D(\ket{K}\bra{K}_A ||\tau_{\nu,A}) \leq \frac2v \Tr[(C^K_A-\nu I)^2] = \frac2v \sum_{\substack{x,y\in A \\ x\neq y}} \abs{C^K_{xy}}^2 .
}{weakETH-mid2}
In the last equality, we used $C_{xx}^K=\nu$ for all $x$.
We denote $\sum_{\substack{x,y\in A \\ x\neq y}} \abs{C^K_{xy}}^2$ by $\Delta_K$.

$\Delta_K$ is computed as
\eq{
\Delta_K:=\sum_{\substack{x,y\in A \\ x\neq y}} \abs{C^K_{xy}}^2 = \frac{1}{L^2}\sum_{\substack{x,y\in A \\ x\neq y}}\sum_{k,k'} \xi_k \xi_{k'} e^{2\pi i(k-k') (x-y)/L}=\sum_{k,k'} \xi_k \xi_{k'} \[ \frac{1}{L^2}\sum_{d: 0<\abs{d}<\ell}(\ell -\abs{d})e^{2\pi i d(k-k')/L}\].
}
In the last equality, we used the fact that there are $\ell-\abs{d}$ pairs of $(x,y)$ satisfying $x-y=d$.
We define the term in the bracket as $Y_{kk'}$:
\eq{
Y_{kk'}:= \frac{1}{L^2}\sum_{d: 0<\abs{d}<\ell}(\ell -\abs{d})e^{2\pi i d(k-k')/L}.
}
Using $\bse_k$ defined in \eref{def-bse}, the matrix $Y$ can be expressed as
\eq{
Y=\frac1L\sum_{d: 0<\abs{d}<\ell} (\ell-\abs{d}) \bse_d\bse_d^\dagger,
}
and hence $Y$ has nonzero eigenvalues $(\ell-\abs{d})/L$ for $d=-\ell+1, -\ell+2,\ldots , \ell-2, \ell-1$ ($d\neq 0$) with eigenvectors $\bse_d$, and zero eigenvalues for other eigenvectors.
In particular, the uniform vector $\bs{1}=(1,1,\ldots ,1)^\top$ is an eigenvector with zero eigenvalue, meaning that 
\eqa{
\sum_{i,j}Y_{ij}=\bs{1}^\top Y\bs{1}=0.
}{sumY-0}

Since $\xi_k\xi_{k'}$ takes one if and only if both $k$ and $k'$ are in $K$ and takes zero otherwise, we have 
\eq{
\bbE_K[\xi_k^2]=\nu
}
and
\eq{
\bbE_K[\xi_k\xi_{k'}]=\bbP_K[k,k'\in K]=\frac{\mx{L-2 \\ n-2}}{\mx{L\\ n}}=\nu^2-\frac{v}{L-1}
}
for $k\neq k'$ with $v:=\nu(1-\nu)$.
We thus have
\eqa{
\bbE_K \Delta_K=\sum_{k,k'} Y_{kk'}\bbE_K[\xi_k\xi_{k'}]=\nu \sum_k Y_{kk}+\( \nu^2-\frac{\nu}{L-1}\) \sum_{k\neq k'} Y_{kk'}=\(v+\frac{v}{L-1}\) \Tr[Y]=\frac{v\ell (\ell-1)}{L-1}.
}{weakETH-mid3}
In the third equality, we used $\sum_{k}Y_{kk}=-\sum_{k\neq k'} Y_{kk'}$, which follows from \eref{sumY-0}.
In the last equality, we used $\Tr[Y]=\frac1L\sum_{d: 0<\abs{d}<\ell} (\ell-\abs{d})=\frac{\ell (\ell-1)}{L}$.

Combining Eqs.~\eqref{weakETH-mid2} and \eqref{weakETH-mid3}, we arrive at
\eq{
\bbE_K \| \ket{K}\bra{K}_A -\tau_{\nu,A}\|_1\leq \sqrt{\frac2v}\bbE_K\sqrt{\Delta_K}\leq \sqrt{\frac2v \bbE_K\Delta_K}=\sqrt{\frac{2\ell(\ell-1)}{L-1}}.
}
Denoting by $\delta_L$ the difference between $\tau_{\nu,A}$ and $\Omega_{n,A}$ in terms of $L_1$-norm, we apply the Markov inequality and obtain
\eq{
\bbP_K[\| \ket{K}\bra{K}_A -\Omega_{n,A}\|_1 \geq \ep]\leq \frac{1}{\ep} \( \sqrt{\frac{2\ell(\ell-1)}{L-1}}+\delta_L\) .
}
If $\lim_{L\to \infty} \frac{\ell^2}{L}=0$ is satisfied, its right-hand side converges to zero in the large $L$ limit.


\subsection{Violation of weak ETH for $\abs{A}\sim L^{1/2}$}

Since we have an opposite direction bound on $\| \ket{K}\bra{K}_A-\Omega_{n,A}\|_1$ with $\Delta_K$ (\eref{L1-opposite-bound} shown below), to show the violation of weak ETH, it suffices to show $\Delta_K>a$ for a fixed $a>0$ with high probability.
To this end, we compute the variance of $\Delta_K$.
Combining it with the average of $\Delta_K$, we can show that in most cases $\Delta_K$ is away from zero, implying the violation of the weak ETH.

We first introduce the modified matrix of $Y$
\eqa{
M:=Y-\frac{\ell(\ell-1)}{L(L-1)}\( I_L-\frac1L \mx{1&\cdots &1 \\ \vdots &\ddots &\vdots \\1&\cdots &1 }\) ,
}{def-M}
allows us to express the fluctuation of $\Delta_K$ around its mean.
In fact, we have
\eq{
\Delta_K=\bsxi^\top M\bsxi + \frac{\ell(\ell-1)}{L(L-1)}\( \sum_{k=1}^L \xi_k^2 - \frac{1}{L}\(\sum_{k=1}^L \xi_k\)^2 \)=  \bsxi^\top M\bsxi + \frac{\ell(\ell-1)}{L(L-1)}Lv= \bsxi^\top M\bsxi + \bbE_K\Delta_K,
}
where we used $\sum_{k=1}^L \xi_k=n$ and $\xi_k^2=\xi_k$ for all $k$, and thus $\bsxi^\top M\bsxi$ is exactly the fluctuation of $\Delta_K$.
Hence, the variance of $\Delta_K$ is computed as
\eqa{
{\rm Var}\Delta_K=\bbE_K[(\Delta_K-\bbE_K\Delta_K)^2]=\bbE_K[( \bsxi^\top M\bsxi )^2]=\sum_{i,j,k,l} M_{ij}M_{kl}\bbE_K[\xi_i\xi_j\xi_k\xi_l].
}{noweakETH-mid}

An advantage to use $M$ lies in the fact that its diagonal elements and the sum in each row is zero:
\eq{
M_{kk}=0, \hspace{15pt}
\sum_{k'=1}^L M_{kk'}=0,
}
which simplifies the calculations of variance.
In fact, owing to the first condition, the summand in the right-hand side of \eref{noweakETH-mid}, $M_{ij}M_{kl}\bbE_K[\xi_i\xi_j\xi_k\xi_l]$, is nonzero only if $i\neq j$ and $k\neq l$.
Thus, we have only three possible cases:
\be{
\item The set of indices have two members: $\{i,j\}=\{k,l\}$.
\item The set of indices have three members: $\abs{\{i,j\}\cap \{k,l\}}=1$.
\item The set of indices have four members.
}
The first case has two possibilities, $i=k$ and $i=l$, and thus this contribution reads
\eq{
2\sum_{i,j} M_{ij}^2\bbE_K[\xi_i^2\xi_j^2]=2\pi_2\|M\|_2^2
}
with $\pi_2=\bbE_K[\xi_1^2\xi_2^2]$.
The second case has four possibilities, $i=k$, $i=l$, $j=k$, and $j=l$, and thus this contribution reads
\eq{
4\sum_{i\neq j}\sum_{l\neq i,j} M_{ij}M_{il} \bbE_K[\xi_i\xi_j^2\xi_l]=4\pi_3 \sum_{i\neq j}M_{ij}(-M_{ij})=-4\pi_3 \|M\|_2^2, 
}
with $\pi_3=\bbE_K[\xi_1^2\xi_2\xi_3]$.
To compute the third case, we notice
\eq{
\sum_{i,j,k,l}M_{ij}M_{kl}=\( \sum_{i,j}M_{ij}\)^2=0,
}
and thus using the above two calculations we have
\eq{
\pi_4 \sum_{\substack{i,j,k,l \\ i,j,k,l \text{ are distinct}}}M_{ij}M_{kl}=\pi_4(-2\|M\|_2^2+4\|M\|_2^2)=2\pi_4\|M\|_2^2
}
with $\pi_4=\bbE_K[\xi_1\xi_2\xi_3\xi_4]$.
Inserting them and \eref{def-M} into \eref{noweakETH-mid}, we obtain an explicit expression of the variance of $\Delta_K$:
\eq{
{\rm Var} \Delta_K =2(\pi_2-2\pi_3+\pi_4)\|M\|_2^2=\frac{2 n(n-1)(L-n)(L-n-1)}{L(L-1)(L-2)(L-3)}\( \frac{\ell(\ell-1)(2\ell-1)}{3L^2}-\frac{\ell^2(\ell-1)^2}{L^2(L-1)}\) ,
}
where we used
\eq{
\pi_2-2\pi_3+\pi_4=\bbE_K[\xi_1\xi_2(1-\xi_3)(1-\xi_4)]=\frac{\mx{ L-4\\ n-2}}{\mx{L\\ n}}=\frac{n(n-1)(L-n)(L-n-1)}{L(L-1)(L-2)(L-3)},
}
and
\balign{
\Tr[Y^2]=\frac{1}{L^2}\sum_{d, d': 0<\abs{d}, \abs{d'}<\ell} (\ell-\abs{d}) (\ell-\abs{d'}) \Tr[\bsu_d\bsu_d^\dagger\bsu_{d'}\bsu_{d'}^\dagger]=\frac{1}{L^2}\sum_{d: 0<\abs{d}<\ell} (\ell-\abs{d})^2=\frac{\ell(\ell-1)(2\ell-1)}{3L^2}.
}
For large $L$, ${\rm Var} \Delta_K$ behaves as
\eq{
{\rm Var} \Delta_K\sim \frac{4v^2\ell^3}{3L^2}.
}

We recall that the average of $\Delta_K$ is given by $\bbE_K\Delta_K=\frac{v\ell (\ell-1)}{L-1}$ (\eref{weakETH-mid3}), which does not vanish in the $L\to \infty$ limit if $\lim_{L\to \infty}\frac{\ell^2}{L}>0$ and $v>0$.
Applying Chebyshev's inequality, we find that the probability of small $\Delta_K$ vanishes as $\ell\to \infty$:
\eq{
\bbP_K\[ \Delta_K < \frac{v\ell (\ell-1)}{2(L-1)} \] \leq \bbP_L\[ \abs{\Delta_K - \frac{v\ell (\ell-1)}{L-1}}\geq  \frac{v\ell (\ell-1)}{2(L-1)} \] \leq \frac{4(L-1)^2{\rm Var} \Delta_K}{v^2\ell^2 (\ell-1)^2},
}
whose right-hand side behaves as $\frac{16}{3\ell}$.

Finally, since both $\ket{K}\bra{K}_A$ and $\tau_{\nu,A}$ are products of independent Bernoulli distributions (see \eref{rho-Bernoulli}), their fidelity can be computed as
\eq{
F(\ket{K}\bra{K}_A, \tau_{\nu,A})=\prod_{j=1}^\ell (\sqrt{\lmd_j\nu}+\sqrt{(1-\lmd_j)(1-\nu)})\leq \exp\( -\frac12 \sum_{j=1}^\ell (\lmd_j-\nu)^2\) =e^{-\Delta_K/2}.
}
Here we used an elementary inequality $\sqrt{ab}+\sqrt{cd}\leq \sqrt{(a+c)(b+d)}\leq e^{[(a+c)(b+d)-1]/2}$ with $a=\lmd_j$, $b=\nu$, $c=1-\nu$, and $d=1-\lmd_j$.
Using the Fuchs–van de Graaf inequality, the fidelity and the trace distance are directly connected as
\eqa{
\|\ket{K}\bra{K}_A- \tau_{\nu,A}\|_1\geq 2(1-F(\ket{K}\bra{K}_A, \tau_{\nu,A}))\geq 2(1-e^{-\Delta_K/2}).
}{L1-opposite-bound}
Combining them, we arrive at 
\eq{
\bbP_K\[ \|\ket{K}\bra{K}_A- \tau_{\nu,A}\|_1\geq 2(1-e^{-v\ell(\ell-1)/4(L-1)})\] \geq 1-\frac{6}{\ell}
}
for large $L$ and $\ell$.

\section{Relaxation}\lb{s:relax}

In the following, we work with the nonperturbed free-fermion Hamiltonian $H'^{0,L}$ (\eref{def-H'}) when proving the absence of degeneracies.
On the other hand, we work with the original spin Hamiltonian $H=H^{0,L}+\ep_LV^L$ (\eref{def-H}) when proving the absence of resonances.

Note that owing to the continuity, if $\ep_L$ is sufficiently small, the eigenstates of $H$ and the diagonal ensemble for $\ket{X}$ is close to those of $H^{0,L}$.
Hence, our previous results on the convergence of the diagonal ensemble to the thermal state and the validity and violation of weak ETH for $H^{0,L}$ also hold for a perturbed Hamiltonian $H$.

\subsection{No degeneracy in the nonperturbed Hamiltonian}

The absence of degeneracy in $H'^{0,L}$ has essentially been shown in Ref.~\cite{ST24}.

\bpro{[Nondegeneracy of twisted free fermion chains~\cite{ST24}]
For a fixed particle number $N$ and odd prime $L$, the Hamiltonian $H'^{0,L}$ given in \eref{def-H'} is nondegenerate for all but finitely many values of $\theta\in [0,2\pi)$.
In particular, for all $\theta\neq 0$ with
\eq{
\abs{\theta}\leq \frac{1}{(4N+2L)^{(L-1)/2}}
}
the Hamiltonian $H'^{0,L}$ is nondegenerate.
}

We remark that there is no degeneracy between eigenstates in different particle-number sectors.
Since the absolute value of an eigenenergy of the hopping terms with particle number $N$ is bounded from above by $2\abs{t_L}N$, we set $t_L$ as satisfying $0<4\abs{t_L}L<1$, with which the absence of degeneracy in $H'^{0,L}$ is guaranteed.

\subsection{No resonance in the perturbation term}

In this subsection, we construct $V^L$ in the form of \eref{def-VL} recursively such that $V^L$ has no resonance (i.e., $E_a-E_b=E_c-E_d\neq 0$ implies $a=c$ and $b=d$).
Precisely, we show the following lemma:

\blm{
Suppose that there exist $h_j$ and $g_j$ ($1\leq j\leq L-1$) with which $V^L$ satisfies the following two conditions.
\be{
\item $V^L$ has no resonance.
\item All eigenstates of $V^L$ have distinct expectation values of the rightmost $z$ magnetization (i.e., $\braket{E_a|\sigma^z_L|E_a}\neq\braket{E_b|\sigma^z_L|E_b}$ for all $a\neq b$).
}
Then, there exist $h_j$ and $g_j$ ($1\leq j\leq L$) with which $V^{L+1}$ satisfies the above two conditions.
}

Since $V^1=\sigma_1^z$ satisfies these two conditions, we can recursively construct $V^L$ with no resonance.
Note that the second condition is necessary for the recursive proof of the absence of resonance.

Applying the technique of Haung and Harrow~\cite{HH19-s} (shown in the next subsection) to the parameter set $\{ h_j, g_j\}_j$, we concluded that $V^L$ with almost all choices of $\{h_j, g_j\}_j$ have no resonance.

\bpf
We use the same $h_j$ and $g_j$ ($1\leq j\leq L-1$) as in the assumed $V^L$ and investigate suitable $h_L$ and $g_L$.
For brevity, we denote $h_L$ and $g_L$ by $h$ and $g$, respectively.
Then $V^{L+1}$ can be written as
\eq{
V^{L+1}(g,h)=V^L\otimes I +h\frac{\sigma^x_{L+1}+\sigma^z_{L+1}}{\sqrt{2}}+g\sigma^z_L\sigma^z_{L+1}.
}

Let $\ket{1}:=\cos \frac\pi8 \ket{\up}+\sin \frac\pi8\ket{\down}$ and $\ket{-1}:=-\sin \frac\pi8 \ket{\up}+\cos \frac\pi8\ket{\down}$ be the eigenstates of $\frac{\sigma^x_{L+1}+\sigma^z_{L+1}}{\sqrt{2}}$ with eigenvalues $\pm 1$.
Then, the eigenstates and their eigenvalues of the decoupled perturbation term $V^{L+1}(0,h)$ can be expressed as
\eq{
\ket{E_a,s}=\ket{E_a}\otimes\ket{s}, \hspace{15pt} E_{a,s}=E_a+sh
}
with $s=\pm1$.
Denoting the minimum difference of two level spacings by
\eq{
\delta:=\min_{\{a,b\}\neq \{c,d\}} \abs{E_a+E_b-E_c-E_d}>0,
}
we set parameter $h$ as satisfying $0<h<\frac \delta 8$.
Under this choice, the resonant event in $V^{L+1}(0,h)$
\eq{
0=E_{a,s}+E_{b,s'}-E_{c,t}-E_{d,t'}=E_a+E_b-E_c-E_d+(s+s'-t-t')h
}
occurs only when $\{a,b\}=\{c,d\}$ and $s+s'=t+t'$.
Nontrivial resonant pairs of $V^{L+1}(0,h)$ are thus only the following case with $a\neq b$:
\eqa{
E_{a,1}+E_{b,-1}-E_{a,-1}-E_{b,1}=0.
}{resonance-V0}

Now we add the interaction $g$ to lift the resonance.
Due to the continuity of the spectrum, if $g$ is sufficiently small, all the non-resonant pairs in $V^{L+1}(0,h)$ are still non-resonant.
Thus, to prove the absence of resonance, it suffices to show the removal of all the resonances in the form of \eref{resonance-V0} for a suitable finite $g$.
The perturbative expansion of ${E_{a,s}(g)}$ to first order in $g$ reads
\balign{
E_{a,s}(g)=&E_a+sh+g\braket{E_a,s|\sigma^z_L\sigma^z_{L+1}|E_a,s}+O(g^2) =E_a+sh+\frac{gsz_{a,L}}{\sqrt{2}}+O(g^2),
}
where we defined $z_{a,L}:=\braket{E_a|\sigma^z_L|E_a}$.
Since condition 2 (all $\braket{E_a|\sigma^z_L|E_a}$ take distinct values) tells $z_{a,L}\neq z_{b,L}$ for all $a\neq b$, the aforementioned resonant pairs in $V^{L+1}(0,h)$ become
\eq{
E_{a,1}(g)+E_{b,-1}(g)-E_{a,-1}(g)-E_{b,1}(g)=\sqrt{2}g(z_{a,L}-z_{b,L})+O(g^2),
}
which is nonzero for sufficiently small $g$.
This proves the condition 1 for $V^{L+1}$.

We next show condition 2.
The perturbative expansion of $\ket{E_a,s(g)}$  to first order in $g$ reads
\balign{
\ket{E_a,s(g)}=&\ket{E_a,s}+g\sum_{(b,t)(\neq (a,s))}\frac{\braket{E_b,t|\sigma^z_L\sigma^z_{L+1}|E_a,s}}{E_a+sh-E_b-th}\ket{E_b,t}+O(g^2).
}
Thus, the expectation value of $\sigma^z_{L+1}$ for $\ket{E_a,s(g)}$ reads
\balign{
\braket{E_a,s(g)|\sigma^z_{L+1}|E_a,s(g)}=&\frac{s}{\sqrt{2}}+2g {\rm Re } \sum_{(b,t)(\neq (a,s))}\frac{\braket{E_b,t|\sigma^z_L\sigma^z_{L+1}|E_a,s}}{E_a+sh-E_b-th}\braket{E_a,s|\sigma^z_{L+1}|E_b,t}+O(g^2) \nt \\
=&\frac{s}{\sqrt{2}}+2g {\rm Re } \sum_{t(\neq s)}\frac{\braket{E_a,t|\sigma^z_L\sigma^z_{L+1}|E_a,s}}{sh-th}\braket{s|\sigma^z|t}+O(g^2) \nt \\
=&\frac{s}{\sqrt{2}}+g\frac{z_{a,L}}{2sh}+O(g^2).
}
In the third equality, we used $\abs{\braket{1|\sigma^z|-1}}^2=\frac12$.
Since all $z_{a,L}$ take distinct values, for sufficiently small $g$ the right-hand side also takes distinct values for distinct pairs $(a,s)$.
This completes the proof of condition 2 for $V^{L+1}$.

\epf

\subsection{No resonance in the total Hamiltonian}

We have shown that $V^L$ constructed in the previous subsection has no resonance.
We shall show that $H(\ep_L)=H^{0,L}+\ep_LV^L$ given in \eref{def-H} has no resonance for all but finitely many values of $\ep_L$.
This directly follows from the technique shown by Huang and Harrow~\cite{HH19-s}, which is inspired from Ref.~\cite{KLW15-s}:

\bpro{[Huang-Harrow~\cite{HH19-s}]
Consider a parametrized Hamiltonian $H(s)=H_0+sV$.
Suppose that there exists $s$ such that $H(s)$ has no resonance.
Then, $H(s)$ has no resonance for all but finitely many values of $s$.
}

In our Hamiltonian $H(\ep_L)=H^{0,L}+\ep_LV^L$, setting $\ep_L$ sufficiently large, we find that the spectrum is dominated by $V^L$, which has no resonance.
Thus, the assumption of the above proposition is satisfied, meaning that $H(\ep_L)=H^{0,L}+\ep_LV^L$ has no resonance for all but finitely many values of $\ep_L$.

\subsection{Large effective dimension and proof of relaxation}

To finish the proof of relaxation (vanishing temporal fluctuation), we employ the following proposition.

\bpro{[Relaxation from large effective dimension~\cite{Lin09-s}]
Suppose that Hamiltonian $H$ has no degeneracy and no resonance.
Let $\omega$ be the diagonal ensemble of an initial state $\rho(0)$.
Let $A$ be a subsystem with Hilbert space dimension $d_A$.
Then, using the effective dimension 
\eq{
\Deff:=\( \sum_i (\braket{E_i|\rho(0)|E_i})^2\)^{-1},
}
the average of the temporal fluctuation in subsystem $A$ is bounded from above as
\eq{
\overline{\|\rho_A(t)-\omega_A\|_1}\leq \frac{d_A}{\sqrt{\Deff}}.
}
}

We shall evaluate the effective dimension of a Fock state $\ket{X}$ under the unperturbed Hamiltonian $H'^{0,L}$.
Using the Fourier matrix $F$, its effective dimension can be expressed as
\eq{
\Deff^{-1}=\sum_{\abs{K}=n}\abs{\braket{X|K}}^4=\sum_{\abs{K}=n}\abs{\det[(F)_{X,K}]}^4.
}
Since all the matrix elements of $F$ have their absolute values $\frac{1}{\sqrt{L}}$, using the Hadamard determinant inequality \eqref{Hadamard-2}, we have
\eq{
\abs{\det (F)_{X,K}}\leq \nu^{n/2},
}
where $\nu=\frac nL$ is the particle density.
We thus have
\eq{
\Deff^{-1}\leq \nu^n \sum_{\abs{K}=n}\abs{\braket{X|K}}^2=\nu^n
}

Inserting $d_A=2^{\ell}$, we have
\eq{
\frac{d_A}{\sqrt{\Deff}}\leq e^{L\( \frac\nu2 \ln \nu + \frac{\ell}{L}\ln 2\)}.
}
Since $\ln \nu<0$ ($0<\nu<1$), for any $\ell=o(L)$, the right-hand side goes to zero as $L\to \infty$, which completes the proof of relaxation.

\end{document}